\documentclass[prx,twocolumn,english,superscriptaddress,floatfix,longbibliography]{revtex4-2}

\usepackage{amsmath,amssymb,amsfonts,amsthm}
\usepackage{braket}
\usepackage{physics}
\usepackage{graphicx}
\usepackage{xcolor}
\usepackage{hyperref}

\hypersetup{
    colorlinks=true,
    citecolor=blue,
    linkcolor=magenta,
    urlcolor=magenta,
}

\DeclareMathOperator*{\argmin}{argmin}

\newcommand{\dif}{\mathrm{d}}
\newcommand{\Torus}{\mathbb{T}}
\newtheorem*{mainthmformal}{Theorem~\ref*{thm:main-ground-energy}}

\newtheorem{theorem}{Theorem}
\newtheorem{lemma}{Lemma}
\newtheorem{corollary}{Corollary}

\newtheorem{remark}{Remark}

\begin{document}

\title{Parallel quantum phase estimation for non-eigenstate input states}

\author{Ryosuke Kimura}
\email{u294831i@ecs.osaka-u.ac.jp}
\affiliation{Graduate School of Engineering Science, The University of Osaka, 1-3 Machikaneyama, Toyonaka, Osaka 560-8531, Japan}

\author{Kosuke Mitarai}
\email{mitarai.kosuke.es@osaka-u.ac.jp}
\affiliation{Graduate School of Engineering Science, The University of Osaka, 1-3 Machikaneyama, Toyonaka, Osaka 560-8531, Japan}
\affiliation{Center for Quantum Information and Quantum Biology, The University of Osaka, 1-2 Machikaneyama, Toyonaka 560-0043, Japan}

\begin{abstract}
Quantum phase estimation (QPE) is a cornerstone of quantum
algorithms designed to estimate the eigenvalues of a unitary
operator. Parallelization over entangled copies of the input
state has recently attracted attention as a way to reduce the
circuit depth without increasing the total number of queries;
for QPE, however, such strategies have been known to work only
when the input state is an eigenstate, and their applicability to
general input states has remained unclear. In this work, we
focus on ground-state energy estimation: we identify the
conditions under which parallelization can reduce the circuit
depth without increasing the total number of queries and propose
a parallel QPE algorithm adapted to them. First, by analyzing
the quantum Fisher information of a broad class of single-layer
parallel circuits, we show that, when the occupied energies and
overlaps are unknown, Heisenberg scaling with respect to the
number of copies can be achieved only below a threshold set by
the ground-state overlap of the input state; in contrast, when
the relative energy gaps are known, it can be achieved without
such a threshold. Second, motivated by this observation, we
propose a parallel QPE algorithm for input states supported on
two energy levels, for which the relative phase is determined by
a single energy gap: it first estimates this gap and then probes
the parallel copies at a time when the two components align in
phase, so that the input state effectively behaves as an
eigenstate. We prove that the algorithm achieves near-Heisenberg
scaling in the total Hamiltonian-evolution time at fixed
confidence, even when the input state is not close to the ground
state, while the circuit depth remains on the order of the
inverse energy gap, growing only logarithmically with the inverse
target precision. We further show that these guarantees persist
under a small residual overlap with additional eigenstates.

\end{abstract}

\maketitle

\section{Introduction}
\label{sec:introduction}

Quantum phase estimation (QPE) is one of the most useful subroutines in
quantum computing and plays a crucial role in many promising applications
such as quantum chemistry and material
science~\cite{nielsen2010quantum,aspuru2005simulated,whitfield2011simulation,reiher2017elucidating}.
Given a unitary operator $U$ and an input state, QPE estimates an eigenphase
of $U$ by repeatedly applying controlled-$U$ operations between an ancillary
qubit and the input state, and by reading out the phase that the ancilla has
accumulated.
 
Conventional sequential approaches to QPE improve precision by
increasing either the number of controlled-$U$ operations within
each circuit or the number of samples collected from a fixed
circuit. The former can achieve Heisenberg-limited scaling in the
total evolution time, but requires a circuit depth
$\mathcal{O}(\varepsilon^{-1})$ for a target precision
$\varepsilon$, so that higher precision requires deeper
circuits~\cite{nielsen2010quantum,Lin_QPE,Dong_QPE,QCELS,CS,Wang_QPE,2402.01013,MM-QCELS,RMPE}.
The latter keeps the circuit depth fixed, but the estimation
error decreases only as $1/\sqrt{N}$ with the number of samples
$N$, corresponding to the standard quantum
limit~\cite{Giovannetti2004,Giovannetti2006}.
 
Another approach is to improve precision by applying controlled-$U$
operations in parallel to multiple copies of the input state,
rather than increasing the number of sequential applications
within each circuit. A naive implementation executes $P$
independent circuits of fixed depth simultaneously and combines
their outcomes, but the estimation error decreases only as
$1/\sqrt{P}$, as in fixed-depth sampling with sequential methods. To achieve a $1/P$
error scaling, previous studies have used entanglement to
correlate the parallel circuits, for example by preparing the
ancilla qubits in a Greenberger--Horne--Zeilinger (GHZ) state. In quantum metrology, it is well established that such
entanglement-assisted parallel strategies achieve the same Heisenberg
scaling as the sequential
one~\cite{Giovannetti2004,Giovannetti2006,Belliardo2020}.
This strategy has recently been carried over to quantum amplitude
estimation, where it achieves near-Heisenberg scaling with a circuit
depth only logarithmic in the precision~\cite{OshioPAE}.
It also applies directly to QPE whenever the input state is an
eigenstate of $U$: each copy then acquires the same eigenphase, and
the parallel circuit reproduces the statistics of a sequential circuit
of $P$ times the depth~\cite{Braun2022ParallelQPE}.
For a general input state, however, the extension is not
straightforward. As we show in Sec.~\ref{subsec:single-round-qfi},
for a broad class of parallel circuits, entanglement yields a
genuine advantage only up to a degree of parallelization $P$ set
by the ground-state overlap of the input state: the $1/P$ error
scaling persists below this threshold, but beyond it the error
improves no faster than $1/\sqrt{P}$, as in the naive
implementation. Exploring what parallelization can bring to QPE, and under which
conditions it is possible, is of interest from both a practical
and a fundamental point of view.

In this work, we focus on ground-state energy estimation and make two
main contributions. First, we identify conditions under which
parallel QPE can achieve Heisenberg-limited scaling for general input
states. We consider a broad class of circuits that apply a single
layer of controlled evolutions simultaneously to multiple copies of
the input state. By analyzing the quantum Fisher information of the output state,
we show that, when the occupied energies and overlaps are
all unknown, the estimation error can decrease as $1/P$ only for
$P$ below a threshold set by the ground-state overlap of the input
state; beyond this threshold, the error improves only as
$1/\sqrt{P}$, no better than the naive parallelization. In contrast, when the relative energy gaps between the occupied
levels are known, the resulting lower bound on the estimation error decreases as $1/P$ regardless of the overlaps, so that the $1/P$ scaling can be expected to be recovered.

Second, motivated by this observation, we propose a
parallel QPE algorithm for input states that are mostly supported on
two energy levels---for example, the ground state and one excited state---for
which the relevant relative phase is determined by a single energy
gap, and we show that this expectation is indeed realized. The
algorithm first estimates this gap and then probes the parallel
copies at a time when the two eigenphases align in phase, so that the
input state effectively behaves as an eigenstate. We prove that the
resulting estimator achieves near-Heisenberg scaling in the total
Hamiltonian-evolution time at fixed confidence, even when the input
state is not close to the ground state, while the circuit depth
remains on the order of the inverse energy gap, growing only
logarithmically with the inverse target precision.
As summarized in Table~\ref{tab:comparison}, sequential methods
achieve the Heisenberg scaling only with a circuit depth scaling as
$\varepsilon^{-1}$, and those with a fixed depth require a total
evolution time scaling as $\varepsilon^{-2}$.
In contrast, parallelization offers the advantage of achieving
near-Heisenberg scaling while the circuit depth grows only
logarithmically with the inverse target precision
$\varepsilon^{-1}$.
 
The remainder of this paper is organized as follows.
In Sec.~\ref{sec:preliminary}, we describe the problem setting,
the resource metrics, and the parallel circuit.
In Sec.~\ref{subsec:single-round-qfi}, we derive a quantum Fisher information bound
on ground-state energy estimation by single-round
parallel circuits.
In Sec.~\ref{sec:main-results}, we present the two-level parallel
quantum phase estimation algorithm and establish its accuracy
and resource guarantees.
In Sec.~\ref{sec:numerical-simulations}, we numerically investigate
the error scaling and its dependence on the ground-state overlap.
We provide detailed derivations and analyze robustness to
residual spectral weight in the appendices.

\begin{table*}[t]
    \caption{Comparison with previous methods for estimating the ground-state energy to a
    target precision $\varepsilon$. $\Delta$ is the energy gap.
    All entries suppress the dependence on the ground-state overlap, and
    $\widetilde{O}$ further suppresses polylogarithmic factors;
    ``fixed depth'' refers to a circuit depth independent of
    $\varepsilon$ up to logarithmic factors.}
    \label{tab:comparison}
    \begin{ruledtabular}
    \begin{tabular}{lccc}
        Method & Circuit depth & Total evolution time
        & Degree of parallelization\\
        \hline
        Sequential, Heisenberg-limited~\cite{nielsen2010quantum,Lin_QPE,Dong_QPE,QCELS,CS,Wang_QPE,2402.01013,MM-QCELS,RMPE}
        & $\widetilde{\mathcal O}(\varepsilon^{-1})$
        & $\widetilde{\mathcal O}(\varepsilon^{-1})$ & ---\\
        Sequential, fixed depth~\cite{Wang_QPE,2402.01013,MM-QCELS}
        & $\widetilde{\mathcal O}(\Delta^{-1})$
        & $\widetilde{\mathcal O}(\Delta\varepsilon^{-2})$ & ---\\
        This work
        & $\widetilde{\mathcal O}(\Delta^{-1})$
        & $\widetilde{\mathcal O}(\varepsilon^{-1})$
        & $\Theta(\Delta/\varepsilon)$\\
    \end{tabular}
    \end{ruledtabular}
\end{table*}

\section{Preliminary}
\label{sec:preliminary}

\subsection{Problem Setup}
\label{subsec:problem-setup}

Let $H$ be a Hermitian operator acting on an $n$-qubit system, normalized
so that $\|H\|\leq\pi$ in the operator norm, with spectral decomposition
\begin{equation}
    H=\sum_{j=0}^{2^n-1} E_j\ket{E_j}\!\bra{E_j},
    \qquad
    E_0<E_j\quad(j\geq1),
    \label{eq:spectral-decomposition}
\end{equation}
where $\{\ket{E_j}\}_{j=0}^{2^n-1}$ are orthonormal eigenstates and
degenerate eigenvalues are listed with multiplicity.
Our objective is to estimate the ground-state energy $E_0$.

We assume access to a state-preparation unitary $U_\psi$ that prepares
the input state
\begin{equation}
    \ket{\psi}
    =U_\psi\ket{0^n}
    =\sum_{j=0}^{2^n-1} \alpha_j\ket{E_j},
    \qquad
    \alpha_j\in\mathbb{C},
    \label{eq:general-input-state}
\end{equation}
and we write the overlap with each eigenstate as
\begin{equation}
    c_j:=|\alpha_j|^2,
    \qquad
    \sum_{j=0}^{2^n-1} c_j=1.
    \label{eq:probability-overlaps}
\end{equation}
We call $\ket{E_j}$ an \emph{occupied} eigenstate if $c_j>0$,
and denote by $L$ the number of occupied eigenstates.
Assuming $c_0>0$, we label the excited eigenstates so that the
occupied eigenstates are $\ket{E_0},\ldots,\ket{E_{L-1}}$.

For a simulation time $t\in\mathbb{R}$, we assume access to
the Hamiltonian evolution $e^{\mathrm{i}Ht}$ and its controlled version,
\begin{equation}
    \ket{0}\!\bra{0}\otimes I
      +\ket{1}\!\bra{1}\otimes e^{\mathrm{i}Ht}.
    \label{eq:controlled-evolution}
\end{equation}
The choice of sign in the exponential is conventional; using
$e^{-\mathrm{i}Ht}$ changes only the sign of the estimated phase.
In our resource counting, we assign both operations the same
evolution time $|t|$ and neglect implementation-dependent
overheads associated with adding control.
We justify this convention for standard digital simulation
methods in Appendix~\ref{app:controlled-evolution-cost}.

There are three key metrics to quantify the computational costs.
The first, $T_H$, is the sum of the absolute Hamiltonian-evolution times across all circuit executions and system registers.
The second, $D_H$, is the maximum Hamiltonian-evolution time among all executed circuits, where simultaneous evolutions within each layer contribute only their maximum duration.
The third, $P$, is the degree of parallelization, i.e., the number of controlled Hamiltonian evolutions performed simultaneously in a
single circuit, or equivalently, the number of system copies that
the circuit acts on.

\subsection{Parallel quantum circuit and output distribution}
\label{subsec:parallel-circuit}

\begin{figure}[t]
    \centering
    \includegraphics[width=\columnwidth]{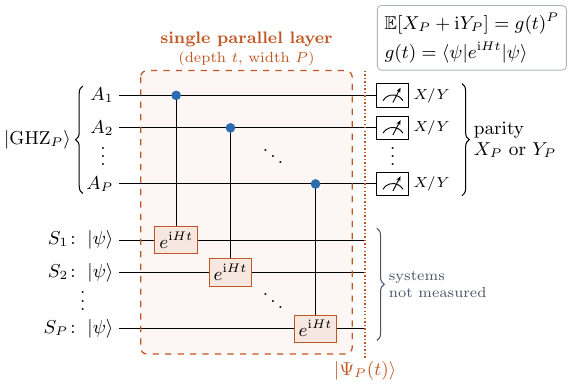}
    \caption{Parallel quantum circuit for ground-state energy
    estimation. The circuit prepares the ancilla qubits
    $A_1,\ldots,A_P$ in the GHZ state
    $(\ket{\boldsymbol{0}}+\ket{\boldsymbol{1}})/\sqrt{2}$
    and initializes each system register $S_j$ in $\ket{\psi}$.
    It applies controlled evolutions $e^{\mathrm{i}Ht}$ to all
    pairs $(A_j,S_j)$ in a single parallel layer.
    Measurements in the real-part and imaginary-part readout
    settings yield the parity outcomes $X_P$ and $Y_P$ with
    expectation values $\operatorname{Re}[g(t)^P]$ and
    $\operatorname{Im}[g(t)^P]$, respectively.}
    \label{fig:circuit-ghz}
\end{figure}

Figure~\ref{fig:circuit-ghz} shows the parallelized circuit for
ground-state energy estimation. Let $A_1,\ldots,A_P$ denote the
ancilla qubits and $S_1,\ldots,S_P$ the corresponding system
registers. We write
$\ket{\boldsymbol{0}}:=\ket{0}^{\otimes P}$ and
$\ket{\boldsymbol{1}}:=\ket{1}^{\otimes P}$.
The circuit prepares the ancillas in the GHZ state and initializes
each system register in $\ket{\psi}$. It then applies a
controlled-$e^{\mathrm{i}Ht}$ operation to each pair $(A_j,S_j)$
in parallel. This basic GHZ-based parallel structure has also been used in previous
schemes that estimate an eigenphase of a unitary by applying it in
parallel to multiple copies of its
eigenstate~\cite{Braun2022ParallelQPE,chen2026efficient}. Let
\begin{equation}
    \ket{\psi_t}:=e^{\mathrm{i}Ht}\ket{\psi}.
\end{equation}
The joint state after this parallel layer (dashed box in Fig.~\ref{fig:circuit-ghz}) is
\begin{equation}
\begin{aligned}
\ket{\Psi_P(t)}
&=
\frac{1}{\sqrt{2}}
\ket{\boldsymbol{0}}_A
\ket{\psi}_S^{\otimes P}\\
&\quad+
\frac{1}{\sqrt{2}}
\ket{\boldsymbol{1}}_A
\ket{\psi_t}_S^{\otimes P}.
\end{aligned}
\label{eq:parallel-output-state}
\end{equation}
Because all $P$ controlled evolutions are applied simultaneously in a
single layer, this circuit has degree of parallelization $P$ and
Hamiltonian-evolution depth $|t|$ in the sense of
Sec.~\ref{subsec:problem-setup}.

Let $X_P,Y_P\in\{-1,+1\}$ denote the products of the outcomes $\pm1$
obtained by measuring each ancilla qubit in the $X$ basis, where for
$Y_P$ the qubit $A_1$ is instead measured in the $Y$ basis.
We refer to these two measurements as the real-part and imaginary-part
readout settings, respectively.
We define the complex-valued random variable
\begin{equation}
    Z_P:=X_P+\mathrm{i}Y_P.
    \label{eq:complex-random-variable}
\end{equation}
The output distributions of $X_P$ and $Y_P$ are
\begin{equation}
\Pr(X_P=x\mid t)
=
\frac{
1+x \operatorname{Re}[g(t)^P]
}{2},
\label{eq:x-output-distribution}
\end{equation}
and
\begin{equation}
\Pr(Y_P=y\mid t)
=
\frac{
1+y \operatorname{Im}[g(t)^P]
}{2},
\label{eq:y-output-distribution}
\end{equation}
where $x,y\in\{-1,+1\}$ and
$g(t):=\mel{\psi}{e^{\mathrm{i}Ht}}{\psi}$.
It follows that
\begin{equation}
\begin{aligned}
\mathbb{E}_t[Z_P]
&=
\mathbb{E}_t[X_P]
+\mathrm{i}\mathbb{E}_t[Y_P]\\
&=
g(t)^P.
\end{aligned}
\label{eq:parallel-expectation}
\end{equation}
Whenever $|g(t)|<1$, the magnitude of the measured signal decreases
exponentially with the degree of parallelization $P$, which makes the signal
increasingly difficult to resolve.
In Sec.~\ref{subsec:exact-revival}, we show that the two-level
input state admits simulation times at which $|g(t)|=1$, so
$g(t)^P$ does not decay with $P$.

\section{Quantum Fisher information analysis of single-layer parallel circuits}

\label{subsec:single-round-qfi}

In this section, we identify the conditions under which
parallelization yields a genuine advantage, namely, under which the
quantum Fisher information (QFI) for $E_0$ attainable by
single-layer parallel circuits can grow as $P^2$, so that the lower
bound on the estimation error decreases as $1/P$ rather than as
$1/\sqrt{P}$, as in the naive implementation.
We proceed as follows.
First, we specify the class of circuits under consideration and
compute its output state.
Next, we compute the QFI matrix (QFIM) of this output state and
evaluate how it scales with $P$.
Finally, we compute the QFI for $E_0$ when the energies and the
overlaps are all unknown (Sec.~\ref{subsec:qfi-unknown-energies})
and when the relative energy gaps are known but the overlaps are
unknown (Sec.~\ref{subsec:qfi-known-gaps}), and determine in each
case the range of $P$ over which it grows as $P^2$.

\begin{figure}[t]
    \centering
    \includegraphics[width=\columnwidth]{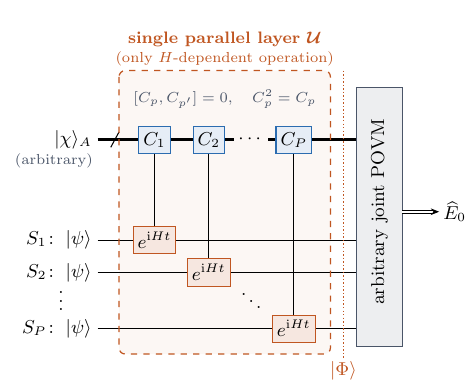}
    \caption{Class of single-round parallel circuits considered in Sec.~\ref{subsec:single-round-qfi}.
    The ancilla register is prepared in an arbitrary state $\ket{\chi}_A$, and each system register $S_p$ is initialized in $\ket{\psi}$.
    The evolution $e^{\mathrm{i}Ht}$ is applied to $S_p$ conditioned on the ancilla projector $C_p$, where $C_1,\ldots,C_P$ mutually commute.
    This single query layer $\mathcal U$ in Eq.~\eqref{eq:single-round-unitary} is the only Hamiltonian-dependent operation and is followed by an arbitrary joint POVM on the ancilla and all system registers, from which the estimate $\widehat{E}_0$ is obtained.
    The GHZ circuit of Fig.~\ref{fig:circuit-ghz} corresponds to $\ket{\chi}_A=(\ket{\boldsymbol{0}}+\ket{\boldsymbol{1}})/\sqrt{2}$ and $C_p=\ket{1}\!\bra{1}_{A_p}$.}
    \label{fig:circuit-qfi}
\end{figure}

We consider the class of single-round parallel circuits shown in Fig.~\ref{fig:circuit-qfi}, which includes the GHZ circuit of Fig.~\ref{fig:circuit-ghz} and previously proposed one-layer parallel QFT-QPE circuits~\cite{Braun2022ParallelQPE}.
Let $\ket{\chi}_A$ be an arbitrary ancilla state and let $C_1,\ldots,C_P$ be commuting binary projectors acting on the ancilla.
We define the unitary that applies the controlled evolutions in a single layer,
\begin{equation}
    \mathcal U
    =\prod_{p=1}^{P}
    \left[
    (I-C_p)\otimes I
    +C_p\otimes e^{\mathrm{i}Ht}
    \right].
    \label{eq:single-round-unitary}
\end{equation}
The $p$th factor acts on the ancilla register $A$ and the system register $S_p$,
and as the identity on all other system registers.
The state immediately after $\mathcal U$ is
\begin{equation}
    \ket{\Phi}
    =\mathcal U
    \left(\ket{\chi}_A\otimes\ket{\psi}^{\otimes P}\right).
    \label{eq:single-round-output-state}
\end{equation}
$C_p$ and the final joint ancilla--system measurement are otherwise arbitrary, but no Hamiltonian-dependent preprocessing is performed before $\mathcal U$.

To see how the QFIM scales with $P$, we compute the output state in
Eq.~\eqref{eq:single-round-output-state} explicitly and find that this
state depends only on the mean energy
$\overline E:=\sum_{\ell}c_\ell E_\ell$ and the gaps
$\Delta_\ell:=E_\ell-E_0$:
\begin{equation}
    \begin{aligned}
        \ket{\Phi}
        ={}&
        e^{\mathrm{i}t\overline E K}
        \exp\!\left(
        \mathrm{i}t\sum_{\ell=1}^{L-1}
        \Delta_\ell\widetilde G_\ell
        \right)\\
        &\times
        \left(\ket{\chi}_A\otimes\ket{\psi}^{\otimes P}\right),
    \end{aligned}
    \label{eq:mean-gap-state-main}
\end{equation}
where
\begin{equation}
    \begin{aligned}
        K&:=\sum_{p=1}^{P}C_p,\\
        \widetilde G_\ell
        &:=\sum_{p=1}^{P}C_p\otimes
        \left(\ket{E_\ell}\!\bra{E_\ell}_{S_p}-c_\ell I\right).
    \end{aligned}
    \label{eq:control-count-main}
\end{equation}

We next compute the QFIM of the output state in
Eq.~\eqref{eq:mean-gap-state-main} to evaluate how it scales with
$P$.
For a pure state, the QFIM has entries~\cite{liu2020quantum}
\begin{equation}
    \begin{aligned}
        \mathcal J_{xy}
        ={}&4\operatorname{Re}\!\big[
        \langle\partial_x\Phi
        |\partial_y\Phi\rangle\\
        &-\langle\partial_x\Phi
        |\Phi\rangle
        \langle\Phi
        |\partial_y\Phi\rangle
        \big],
    \end{aligned}
    \label{eq:qfim-definition-main}
\end{equation}
where $x$ and $y$ run over the unknown parameters and
$\partial_x:=\partial/\partial x$.
We take as these parameters the energies $E_0,\ldots,E_{L-1}$ and
the overlaps $c_1,\ldots,c_{L-1}$, with
$c_0=1-\sum_{a=1}^{L-1}c_a$.
For simplicity, we fix the amplitude phases
$\zeta_\ell:=\arg\alpha_\ell$.
Note that treating these phases as unknown does not change
the QFI scaling with $P$ derived below, as shown in
Appendix~\ref{subsec:unknown-amplitude-phases-app}.
Computing the energy block $J_{\ell m}:=\mathcal J_{E_\ell E_m}$,
$\ell,m=0,\ldots,L-1$, we obtain
(see Appendix~\ref{app:single-round-qfi} for details)
\begin{equation}
    J
    =4\big[
    v\,\boldsymbol c\boldsymbol c^{\mathsf T}
    +b\,(D_c-\boldsymbol c\boldsymbol c^{\mathsf T})
    \big],
    \label{eq:qfim-decomposition-main}
\end{equation}
where
$\boldsymbol c:=(c_0,\ldots,c_{L-1})^{\mathsf T}$,
$D_c:=\operatorname{diag}(c_0,\ldots,c_{L-1})$, and $b$ and $v$
are the mean and variance of $K$ in the ancilla state
$\ket{\chi}_A$, scaled by $t^2$:
\begin{equation}
    b:=t^2\langle K\rangle_\chi,
    \qquad
    v:=t^2\operatorname{Var}_\chi(K).
    \label{eq:b-v-definitions-main}
\end{equation}
We show only the energy block of the QFIM because, as shown in
Appendix~\ref{app:single-round-qfi}, the energy--overlap block
vanishes, $\mathcal J_{E_\ell c_a}=0$ for all $\ell$ and $a$, so that
the unknown overlaps do not affect the estimation of the energies.
In Eq.~\eqref{eq:qfim-decomposition-main}, the first term,
$4v\,\boldsymbol c\boldsymbol c^{\mathsf T}$, originates from the
mean-energy factor in Eq.~\eqref{eq:mean-gap-state-main}, and the
second term, $4b\,(D_c-\boldsymbol c\boldsymbol c^{\mathsf T})$,
from the gap factor.

The terms $4v\,\boldsymbol c\boldsymbol c^{\mathsf T}$ and
$4b\,(D_c-\boldsymbol c\boldsymbol c^{\mathsf T})$ in
Eq.~\eqref{eq:qfim-decomposition-main} scale differently with $P$.
Since the eigenvalues of $K$ lie in $[0,P]$, we obtain
\begin{equation}
    0\leq v\leq \frac{P^2t^2}{4},
    \qquad
    0\leq b\leq Pt^2.
\end{equation}
Thus, at fixed $t$, the first term can grow as $P^2$, whereas the
second term grows at most as $P$.
Since $E_0=\overline E-\sum_{\ell=1}^{L-1}c_\ell\Delta_\ell$, estimating
$E_0$ amounts to combining the information about $\overline E$ and
$\Delta_1,\ldots,\Delta_{L-1}$.
Hence, when $\Delta_1,\ldots,\Delta_{L-1}$ are unknown, even if the
information about $\overline E$ grows as $P^2$, the information about
$\Delta_1,\ldots,\Delta_{L-1}$ grows at most as $P$, so that the QFI for
$E_0$ also grows at most as $P$ (Sec.~\ref{subsec:qfi-unknown-energies}).
If $\Delta_1,\ldots,\Delta_{L-1}$ are known, however,
$4b\,(D_c-\boldsymbol c\boldsymbol c^{\mathsf T})$ does not
contribute to the QFI for $E_0$, which can then grow as $P^2$
(Sec.~\ref{subsec:qfi-known-gaps}).

We next examine when the optimal QFI for estimating $E_0$ scales
linearly or quadratically with $P$.
We consider two cases: all occupied energies and overlaps
are unknown, or all relative energy gaps are known while $E_0$
and the overlaps remain unknown.

\subsection{Unknown energies and overlaps}
\label{subsec:qfi-unknown-energies}
We show that, when the occupied energies and the overlaps
are all unknown, the effective QFI for the ground-state energy
optimized over the circuit class under consideration scales as
$P^2$ for $P\leq P_{\mathrm c}$ and as $P$ for $P>P_{\mathrm c}$,
where $P_{\mathrm c}:=c_0/(1-c_0)$ for $0<c_0<1$.
To show this, we use the effective QFI for $E_0$~\cite{suzuki2020quantum},
which quantifies the precision attainable for $E_0$ when the occupied
excited energies and the overlaps are treated as unknown nuisance
parameters.
It is given by the reciprocal of the $(0,0)$ entry of the inverse of
$J$ in Eq.~\eqref{eq:qfim-decomposition-main}.
Appendix~\ref{app:single-round-qfi} evaluates this effective QFI
as
\begin{equation}
    J_{\mathrm{eff}}
    :=\big([J^{-1}]_{00}\big)^{-1}
    =\frac{4}{\dfrac{1-c_0}{c_0b}+\dfrac{1}{v}},
    \label{eq:effective-qfi-main}
\end{equation}
which we interpret by continuity if $b$ or $v$ vanishes.
Equation~\eqref{eq:effective-qfi-main} shows the overlap
dependence: for a high ground-state overlap, $1-c_0\ll1$, the $v$
term can dominate and $J_{\mathrm{eff}}$ can grow quadratically
with $P$, whereas when the $b$ term dominates,
$J_{\mathrm{eff}}$ grows at most linearly with $P$.

\begin{figure}[t]
    \centering
    \includegraphics[width=\columnwidth]{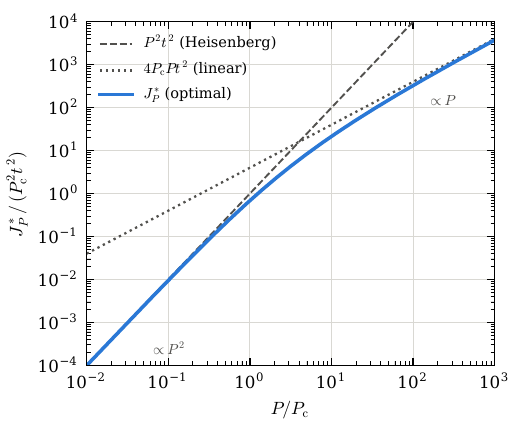}
    \caption{Optimal effective QFI $J_P^*$ of
    Eq.~\eqref{eq:single-round-qfi-bound-main} as a function of the
    degree of parallelization $P$ in units of $P_{\mathrm c}=c_0/(1-c_0)$.
    Normalized in this way, the curve does not depend on the
    ground-state overlap $c_0$.
    The dashed and dotted lines are the asymptotes $(P/P_{\mathrm c})^2$
    and $4P/P_{\mathrm c}$ of Eq.~\eqref{eq:single-round-qfi-bound-main}.}
    \label{fig:qfi-crossover}
\end{figure}

To quantify this crossover, we maximize
Eq.~\eqref{eq:effective-qfi-main} over the ancilla state
$\ket{\chi}_A$ and the control projectors $\{C_p\}$.
Since these choices affect $J_{\mathrm{eff}}$ only through
$(b,v)$, we optimize over the attainable pairs $(b,v)$
in Appendix~\ref{app:single-round-qfi} and obtain
\begin{equation}
    J_{\mathrm{eff}}
    \leq J_P^*
    :=\frac{4P^2t^2}
    {\left(1+\sqrt{1+P/P_{\mathrm c}}\right)^2}.
    \label{eq:single-round-qfi-bound-main}
\end{equation}
This bound is tight: equality $J_{\mathrm{eff}}=J_P^*$
is attained by choosing $C_p=\ket{1}\!\bra{1}_{A_p}$
and
\begin{equation}
    \begin{aligned}
        \ket{\chi}_A
        &=
        \sqrt{1-p_{\mathrm{opt}}}\ket{0}^{\otimes P}
        +\sqrt{p_{\mathrm{opt}}}\ket{1}^{\otimes P},\\
        p_{\mathrm{opt}}
        &:=
        \frac{\sqrt{1+P/P_{\mathrm c}}}
        {1+\sqrt{1+P/P_{\mathrm c}}}.
    \end{aligned}
    \label{eq:optimal-cat-state-main}
\end{equation}
Figure~\ref{fig:qfi-crossover} shows that $J_P^*$ crosses over
from $\Theta(P^2t^2)$ to $\Theta(P_{\mathrm c}Pt^2)$ at
$P\simeq P_{\mathrm c}$.

For $N$ independent executions, the quantum Cram\'er--Rao bound gives
\begin{equation}
    \operatorname{RMSE}(\widehat E_0)
    \geq\frac{1}{\sqrt{NJ_P^*}}
    =\begin{cases}
        \Theta\!\left(\dfrac{1}{P|t|\sqrt N}\right),
        & P\leq P_{\mathrm c},\\[2.5ex]
        \Theta\!\left(\dfrac{1}{|t|\sqrt{NP_{\mathrm c}P}}\right),
        & P>P_{\mathrm c},
    \end{cases}
    \label{eq:single-round-rmse-regimes-main}
\end{equation}
where $\widehat E_0$ is any estimator of $E_0$ that is locally unbiased
with respect to all unknown parameters, including the nuisance
parameters.

\subsection{Known relative gaps and unknown overlaps}
\label{subsec:qfi-known-gaps}

We also find that known relative gaps remove this crossover:
the optimal effective QFI scales quadratically with $P$,
independently of the overlaps.
Suppose that all $\Delta_\ell:=E_\ell-E_0$,
$\ell=1,\ldots,L-1$, are known, while $E_0$ and the overlaps remain unknown.
Since the gaps are fixed, the gap-dependent factor in
Eq.~\eqref{eq:mean-gap-state-main} does not vary with $E_0$.
The second term of Eq.~\eqref{eq:qfim-decomposition-main}
therefore does not contribute to the QFI for $E_0$, and we obtain
\begin{equation}
    J_{\mathrm{known\ gaps}}=4v.
    \label{eq:qfi-known-gaps}
\end{equation}
Thus, only the first term, which can grow as $P^2$, remains.

In this case, the optimal effective QFI is $P^2t^2$,
independently of the overlaps.
The bound $v\leq P^2t^2/4$ is attained by the GHZ ancilla state
with the control projectors
$C_p=\ket{1}\!\bra{1}_{A_p}$.

Although exact knowledge of all relative gaps is a restrictive
assumption, the above result suggests that sufficiently accurate
estimates of these gaps may still enable near-Heisenberg scaling
in parallel QPE.
We pursue this possibility for two-level input states in
Sec.~\ref{sec:main-results}.

\section{Quantum phase estimation for input state supported on two energy eigenstates}
\label{sec:main-results}

This section presents our algorithm for input state supported on two energy eigenstates and its
performance guarantee.
We first describe the main idea.
As shown in Sec.~\ref{subsec:parallel-circuit}, the obstacle to
parallelization is that $g(t)^P$ decays
exponentially with $P$ whenever $|g(t)|<1$.
For a two-level input state, however, $|g(t)|=1$ holds whenever the
simulation time $t$ is an integer multiple of $2\pi/\Delta$, where
$\Delta$ is the energy gap between the two occupied levels: at such a
time, the two eigenstate components of $\ket{\psi}$ align in phase, so
the input state effectively behaves as an eigenstate and $g(t)^P=e^{\mathrm{i}E_0Pt}$ carries the ground-state energy
without attenuation.
Because $\Delta$ is generally unknown, our algorithm first estimates it and then
runs the parallel circuit at $t=2\pi/\widehat{\Delta}$.
Note that this idea is not specific to two-level input states:
for a fixed nonzero ground-state overlap, it applies to an input state whose energy gaps allow us to choose a time $t_*$
satisfying $|g(t_*)|^P=1-\mathcal{O}(P^{-1})$, with resources that depend on both $t_*$ and the cost of estimating it.

In the remainder of this section, we specify the assumptions and the
estimation procedure and establish the performance guarantee.
First, in Sec.~\ref{subsec:two-level-assumption}, we state the
assumptions: the two-level form of the input state and the prior
knowledge available to the algorithm, namely bounds on the energy gap
and on the overlaps.
Second, in
Secs.~\ref{subsec:exact-revival}--\ref{subsec:estimated-revival}, we
present the algorithm and its analysis: we derive the decay-free
simulation times (Sec.~\ref{subsec:exact-revival}), estimate the gap by
parallel amplitude estimation (PAE)~\cite{OshioPAE}
(Sec.~\ref{subsec:pae-gap-calibration}), and run the parallel circuit
at the estimated decay-free time, stating the accuracy and resource
guarantee in Theorem~\ref{thm:main-ground-energy}
(Sec.~\ref{subsec:estimated-revival}).

\subsection{Assumption}
\label{subsec:two-level-assumption}

For simplicity, we first consider an input state supported on two
eigenstates.
The accuracy and resource guarantees also extend to input states
with small total weight on other eigenstates, as stated in
Sec.~\ref{subsec:estimated-revival}.
The input state in Eq.~\eqref{eq:general-input-state} then takes the form:
\begin{equation}
    \ket{\psi}
    =\alpha_0\ket{E_0}+\alpha_i\ket{E_i},
    \qquad
    |\alpha_0|^2+|\alpha_i|^2=1.
    \label{eq:two-level-state-complex}
\end{equation}
Here $\ket{E_i}$ denotes the only occupied excited eigenstate.
Under the labeling introduced in Sec.~\ref{subsec:problem-setup},
$i=1$ in the exact two-level case, but this state need not be
the first excited state of $H$.
The overlaps in Eq.~\eqref{eq:probability-overlaps} then reduce to
$c_0=|\alpha_0|^2$ and $c_i=|\alpha_i|^2=1-c_0$.
We assume $c_0,c_i>0$ because our gap-estimation procedure requires
both eigenstate components to be present.
When $c_0=1$ and $c_i=0$, the input is already an eigenstate,
so we can use it directly in the circuit of
Fig.~\ref{fig:circuit-ghz} to perform parallel phase estimation
without estimating the gap.

In addition, we assume the following prior knowledge.
First, we assume known bounds on the gap,
\begin{equation}
    0<\Delta_{\min}\leq\Delta\leq\Delta_{\max}.
    \label{eq:prior-gap-bounds}
\end{equation}
In our asymptotic analysis, we keep the ratio
$R_\Delta:=\Delta_{\max}/\Delta_{\min}$ fixed.
Second, we assume a known lower bound on the product of the
overlaps,
\begin{equation}
    q:=c_0c_i\geq q_{\min}>0.
    \label{eq:prior-overlap-bound}
\end{equation}
Since a smaller $q$ makes $\Delta$ harder to estimate, as shown in
Sec.~\ref{subsec:pae-gap-calibration}, $P$ must be larger for our
theoretical guarantees to hold; we use $q_{\min}$ to quantify how large
$P$ must be.
Third, we assume that a known interval $I_0=[E_-,E_+]$
containing the ground-state energy is available, satisfying
\[
    E_0\in I_0,
    \qquad
    |I_0|=E_+-E_-\leq \frac{\Delta}{4}.
\]
This interval is used to resolve the phase ambiguity modulo
$2\pi$ in the final energy estimation.
Such an interval can be obtained with high probability using
quantum eigenvalue transformation of unitary matrices
~\cite[Theorem~4]{Dong_QPE}.
This preprocessing requires total Hamiltonian-evolution time
$\widetilde{\mathcal O}((c_0\Delta_{\min})^{-1})$ and depth
$\mathcal O(\Delta_{\min}^{-1}\log(2/c_0))$, where
$\widetilde{\mathcal O}$ suppresses logarithmic factors.
Including this preprocessing does not change the asymptotic
resource scaling of the proposed algorithm described below.

\subsection{Simulation times without signal decay}
\label{subsec:exact-revival}

In this section, we derive the condition on the simulation time $t$ under which $g(t)^P$ does not decay with $P$, namely $|g(t)|=1$.
To this end, we first evaluate the single-copy signal $g(t)=\mel{\psi}{e^{\mathrm{i}Ht}}{\psi}$ for the two-level input state.
Substituting Eq.~\eqref{eq:two-level-state-complex} into this definition and using $H\ket{E_j}=E_j\ket{E_j}$, we obtain
\begin{equation}
    g(t)
    =e^{\mathrm{i}E_0t}
    \left(c_0+c_ie^{\mathrm{i}\Delta t}\right).
    \label{eq:two-level-signal}
\end{equation}
Its squared magnitude is
\begin{equation}
    |g(t)|^2
    =1-4c_0c_i
    \sin^2\!\left(\frac{\Delta t}{2}\right).
    \label{eq:two-level-visibility}
\end{equation}
For $c_0c_i>0$, Eq.~\eqref{eq:two-level-visibility} shows that $|g(t)|=1$ holds if and only if $\Delta t$ is an integer multiple of $2\pi$.
We call the positive times satisfying this condition,
\begin{equation}
    t_n:=\frac{2\pi n}{\Delta},
    \qquad n\in\mathbb{Z}_{>0},
    \label{eq:exact-revival-time}
\end{equation}
the decay-free times.
At a decay-free time, the relative phase $e^{\mathrm{i}\Delta t_n}$ between the two eigenstate components of $\ket{\psi}$ equals unity, and hence
\begin{equation}
    g(t_n)=e^{\mathrm{i}E_0t_n},
    \qquad
    g(t_n)^P=e^{\mathrm{i}E_0Pt_n}.
    \label{eq:exact-revival-signal}
\end{equation}
The input state therefore behaves as an eigenstate with eigenvalue $E_0$ at a decay-free time: the magnitude of $g(t)^P$ equals unity for every $P$, and its phase $E_0Pt_n$ contains no contribution from the excited state.
Because $t_n$ depends on the unknown gap $\Delta$, the remaining problem is to estimate $\Delta$.

\subsection{Estimating $\Delta$}
\label{subsec:pae-gap-calibration}

In this section, we describe how to estimate the gap $\Delta$,
which determines the decay-free times, by
PAE~\cite{OshioPAE}.
The gap $\Delta$ can be inferred from the survival probability
$a_t:=|g(t)|^2$.
Defining
$\tau:=\pi/(\Delta_{\min}+\Delta_{\max})=\Theta(\Delta^{-1})$
and evaluating Eq.~\eqref{eq:two-level-visibility} at $\tau$
and $2\tau$, we obtain a relation that determines $\Delta$
from $a_\tau$ and $a_{2\tau}$:
\begin{equation}
    \cos(\Delta\tau)
    =\frac{1-a_{2\tau}}{2(1-a_\tau)}-1.
    \label{eq:gap-cosine-relation}
\end{equation}
The choice of $\tau$ above keeps $1-a_\tau$ bounded away
from zero and $\cos(\Delta\tau)$ away from $\pm1$, so that
Eq.~\eqref{eq:gap-cosine-relation} can be inverted stably.
Based on this relation, we construct an estimator of $\Delta$
by replacing $a_\tau$ and $a_{2\tau}$ with their
amplitude-estimation estimates $\widehat a_\tau$ and
$\widehat a_{2\tau}$:
\begin{align}
    \widehat C
    &:=\frac{1-\widehat a_{2\tau}}{2(1-\widehat a_\tau)}-1,
    \label{eq:estimated-gap-cosine}\\
    \widehat\Delta
    &:=\frac{\arccos\widehat C}{\tau}.
    \label{eq:gap-estimator}
\end{align}
See Appendix~\ref{app:gap-estimation-success-event} for details,
including the treatment of the exceptional outcome
$\widehat a_\tau=1$, for which the inversion in
Eq.~\eqref{eq:gap-estimator} is undefined.

We next bound the gap-estimation error in terms of the
amplitude-estimation errors.
If both amplitude estimates have additive error at most
$\varepsilon_a$, the gap estimate satisfies
\begin{equation}
    |\widehat\Delta-\Delta|
    =\mathcal{O}\!\left(\frac{\Delta\varepsilon_a}{q}\right),
    \label{eq:gap-additive-scaling}
\end{equation}
as shown in Appendix~\ref{app:gap-estimation-success-event}.

In the next section, we show that amplitude estimates with
$\varepsilon_a=\Theta(P^{-1})$ suffice for ground-state energy
estimation: at $t=2\pi/\widehat\Delta$, the resulting gap estimate gives
$|g(t)|^P=1-\mathcal{O}(P^{-1})$ and shifts the phase of $g(t)^P$ from
$E_0Pt$ by $\mathcal{O}(1)$ with respect to $P$.
Since the phase estimation in Sec.~\ref{subsec:estimated-revival} also
estimates this phase with an $\mathcal{O}(1)$ error, dividing the
estimated phase by $Pt$ gives $E_0$ with an error $\mathcal{O}(P^{-1})$,
as for an eigenstate input.
We use PAE because it achieves this accuracy with depth
$\mathcal{O}(\Delta^{-1}\log P)$ and total Hamiltonian-evolution time
$\mathcal{O}(\Delta^{-1}P\log P)$, so that the gap estimation
preserves the near-Heisenberg scaling of the final estimation of the
ground-state energy.

\subsection{Ground-state energy estimation at the estimated decay-free time}
\label{subsec:estimated-revival}

In this section, we complete the algorithm: we run the parallel
circuit at the estimated decay-free time
$t_*:=2\pi/\widehat\Delta$ and estimate $E_0$ from the phase of
$g(t_*)^P$ by robust phase estimation
(RPE)~\cite{Belliardo2020,OshioPAE}, which is a sequential method
but applies here because $g(t_*)^P$ has essentially the same
outcome distribution as the sequential one.
If $t_*$ were an exact decay-free time, $g(t_*)^P=e^{\mathrm{i}E_0Pt_*}$ as in
Eq.~\eqref{eq:exact-revival-signal}, so that its magnitude
$|g(t_*)|^P=1$ would not decay with $P$ and its phase would
directly encode the ground-state energy.
In practice, however, $\widehat\Delta$ deviates from $\Delta$, so
$t_*$ is only approximately decay-free: the magnitude
$|g(t_*)|^P<1$ decays with $P$, and the residual relative phase
between the two eigenstate components shifts the phase of
$g(t_*)^P$ away from $E_0Pt_*$.
We therefore proceed in two steps.
First, we quantify how the error $\widehat\Delta-\Delta$ makes the
magnitude of $g(t_*)^P$ decay and shifts its phase, and show that
estimating $\Delta$ by PAE yields $|g(t_*)|^P=1-\mathcal{O}(P^{-1})$
and $|E_{\rm eff}-E_0|=\mathcal{O}(\Delta/(c_0P))$, where
$E_{\rm eff}$ is the energy encoded in the phase of $g(t_*)^P$ and is
defined in Eq.~\eqref{eq:effective-energy-main}.
Second, we show that, given these bounds, estimating the phase of
$g(t_*)^P$ by RPE gives $|\widehat E_0-E_0|=\mathcal{O}(\Delta/(c_0P))$
with $T_H=\mathcal{O}(\Delta^{-1}P\log P\log(2/\delta))$ and
$D_H=\mathcal{O}(\Delta^{-1}\log P)$, as stated in
Theorem~\ref{thm:main-ground-energy}.

We first analyze the magnitude and the phase of $g(t_*)^P$ to determine how accurately the energy gap must
be estimated for ground-state energy estimation.
Substituting $\Delta=\widehat\Delta-\varepsilon_\Delta$ and
$\widehat\Delta t_*=2\pi$ into Eq.~\eqref{eq:two-level-signal}
gives
\begin{equation}
    g(t_*)
    =e^{\mathrm{i}E_0t_*}
    \left(c_0+c_ie^{-\mathrm{i}\varepsilon_\Delta\,t_*}\right).
    \label{eq:signal-at-estimated-time}
\end{equation}
Estimating $\Delta$ to accuracy $|\varepsilon_\Delta|=\mathcal{O}(\Delta/P)$
is sufficient for the estimate of $E_0$ to retain the $P^{-1}$ error
scaling of RPE: for such $\varepsilon_\Delta$, the bounds derived in
Appendix~\ref{app:estimated-revival} give
\begin{equation}
    \begin{aligned}
        |g(t_*)|^P
        &=1-\mathcal{O}\!\left(P^{-1}\right),\\
        |E_{\rm eff}-E_0|
        &=\mathcal{O}\!\left(c_i|\varepsilon_\Delta|\right)
        =\mathcal{O}\!\left(\frac{\Delta}{P}\right),
    \end{aligned}
    \label{eq:decay-and-bias-main}
\end{equation}
where
\begin{equation}
    E_{\rm eff}:=E_0+\frac{\vartheta_*}{t_*},
    \qquad
    \phi_*\equiv t_*E_{\rm eff}\pmod{2\pi},
    \label{eq:effective-energy-main}
\end{equation}
and $\vartheta_*$ denotes the argument of
$c_0+c_ie^{-\mathrm{i}\varepsilon_\Delta\,t_*}$ on the branch continuous
at $\varepsilon_\Delta\,t_*=0$.
Thus, the magnitude of $g(t)^P$ does not decay with
$P$, and its phase, $P\phi_*$ modulo $2\pi$, encodes $E_0$ up to a
bias of the same order as the RPE error.

The accuracy of $\Delta$ needed for Eq.~\eqref{eq:decay-and-bias-main}
determines the accuracy of PAE and the Hamiltonian-evolution time and
depth required to estimate $\Delta$.
To make $t_*$ satisfy Eq.~\eqref{eq:decay-and-bias-main}, we set the
amplitude-estimation error for estimating $\Delta$ to
$\varepsilon_a=\Theta(P^{-1})$.
Equation~\eqref{eq:gap-additive-scaling} then gives
$|\varepsilon_\Delta|=\mathcal{O}(\Delta/(qP))$, and
Eq.~\eqref{eq:decay-and-bias-main} gives the energy bias
$|E_{\rm eff}-E_0|=\mathcal{O}(c_i|\varepsilon_\Delta|)
=\mathcal{O}(\Delta/(c_0P))$, where we used $c_i/q=1/c_0$.
Estimating $\Delta$ to this accuracy with probability at least
$1-\delta_a$ by PAE~\cite{OshioPAE} with degree of parallelization $P$
therefore requires total Hamiltonian-evolution time
$T_H^{\rm PAE}=\mathcal{O}\!\left(\Delta^{-1}P\log P\log(2/\delta_a)\right)$
and depth $D_H^{\rm PAE}=\mathcal{O}\!\left(\Delta^{-1}\log P\right)$,
as shown in Eq.~\eqref{eq:appC-pae-evolution-resources}.

Finally, we estimate the phase $\phi_*$ by robust phase estimation
(RPE)~\cite{Belliardo2020,OshioPAE}, using the real- and
imaginary-part readouts of $g(t_*)^{P_k}$ at parallel
degrees $P_k=2^{k-1}$, $k=1,\ldots,K$, with $P_K=P$.
Using the known interval $I_0$ defined in
Sec.~\ref{subsec:two-level-assumption}, we convert the phase
estimate into a ground-energy estimate:
\begin{equation}
    \widehat E_0
    \in \argmin_{u\in I_0}
    d_{\mathbb T}(t_*u,\widehat\phi_*),
    \label{eq:ground-energy-estimator}
\end{equation}
where $d_{\mathbb T}$ denotes circular distance modulo $2\pi$.
The measurement allocation and the phase-estimation guarantee
are given in Appendix~\ref{app:attenuated-rpe}.
Combining this readout with the preceding gap-estimation
procedure yields the following result.

\begin{theorem}[Parallel ground-state energy estimation, informal]
\label{thm:main-ground-energy}
Under the assumptions in
Sec.~\ref{subsec:two-level-assumption},
for any $\delta\in(0,1)$ and sufficiently large $P=2^{K-1}$ with a
positive integer $K$,
the proposed procedure estimates $E_0$ with additive error
\begin{equation}
    |\widehat E_0-E_0|
    =\mathcal{O}\!\left(\frac{\Delta}{c_0P}\right)
    \label{eq:main-additive-bound}
\end{equation}
with probability at least $1-\delta$.
Its total Hamiltonian-evolution time and depth satisfy
\begin{equation}
    \begin{aligned}
        T_H
        &=\mathcal{O}\!\left(
            \frac{P\log P}{\Delta}\log\frac{2}{\delta}
        \right),\\
        D_H
        &=\mathcal{O}\!\left(
            \frac{\log P}{\Delta}
        \right),
    \end{aligned}
    \label{eq:main-resource-bound}
\end{equation}
with maximum degree of parallelization $P$.
\end{theorem}
The proof and detailed resource accounting are given in
Appendix~\ref{app:main-proof}.
Theorem~\ref{thm:main-ground-energy} implies near-Heisenberg
scaling in the total evolution time.
To achieve additive error $\varepsilon_E$ with probability at
least $1-\delta$, choosing
$P=\Theta(\Delta/(c_0\varepsilon_E))$ in
Eq.~\eqref{eq:main-resource-bound} gives
\begin{equation}
    T_H
    =\mathcal{O}\!\left(
        \frac{1}{c_0\varepsilon_E}
        \log\frac{\Delta}{c_0\varepsilon_E}
        \log\frac{2}{\delta}
    \right),
    \label{eq:total-time-target-additive}
\end{equation}
which is the Heisenberg-limited $\varepsilon_E^{-1}$ up to a
logarithmic factor.
Note that sequential methods require depth
$\mathcal{O}(\varepsilon_E^{-1})$ to achieve the Heisenberg scaling
(Sec.~\ref{sec:introduction}), and those at depth
$\mathcal{O}(\Delta^{-1})$ require total evolution time
$\mathcal{O}(\varepsilon_E^{-2})$ up to logarithmic
factors~\cite{Wang_QPE,2402.01013,MM-QCELS}.
In contrast, our algorithm achieves the Heisenberg scaling in
Eq.~\eqref{eq:total-time-target-additive} at depth
$D_H=\mathcal{O}(\Delta^{-1}\log(\Delta/(c_0\varepsilon_E)))$,
which is the advantage of parallelization.

Theorem~\ref{thm:residual-main} in
Appendix~\ref{app:residual-weight} extends
Theorem~\ref{thm:main-ground-energy} to input states with total
weight $c_{\mathrm{res}}:=\sum_{\ell\notin\{0,i\}}c_\ell$ on other eigenstates,
whose energies may be arbitrary: if $c_{\mathrm{res}}\leq\eta/P$ for a fixed
$\eta$ and $P$ is sufficiently large, the ground-state energy estimate satisfies
$|\widehat E_0-E_0|
=\mathcal{O}((1+\eta)\Delta/(c_0P))$
with probability at least $1-\delta$.
The resource scalings are the same as in
Theorem~\ref{thm:main-ground-energy}, with constants that may
depend on $\eta$.
We briefly outline the argument for this extension.
Choosing the same amplitude-estimation accuracy $\varepsilon_a=\Theta(P^{-1})$
as in the two-level case, for which the gap error becomes
$|\varepsilon_\Delta|=\mathcal{O}((1+c_{\mathrm{res}}P)\Delta/(qP))$ because the
residual components shift the survival probabilities by
$\mathcal{O}(c_{\mathrm{res}})$, Appendix~\ref{app:residual-weight} gives,
\begin{equation}
    \begin{aligned}
        |g(t_*)|^P
        &\geq(1-2c_{\mathrm{res}})^P
        \left[1-\mathcal{O}\!\left(P^{-1}\right)\right],\\
        |E_{\rm eff}-E_0|
        &=\mathcal{O}\!\left(\frac{(1+c_{\mathrm{res}}P)\Delta}{c_0P}\right),
    \end{aligned}
    \label{eq:residual-decay-and-bias-main}
\end{equation}
with $E_{\rm eff}$ defined through
$\phi_*\equiv t_*E_{\rm eff}\pmod{2\pi}$ as in
Eq.~\eqref{eq:effective-energy-main}.
For fixed $\eta$ and sufficiently large $P$, the condition
$c_{\mathrm{res}}\leq\eta/P$ ensures that $(1-2c_{\mathrm{res}})^P$ is
bounded below by a positive constant and that
$|E_{\rm eff}-E_0|=\mathcal{O}((1+\eta)\Delta/(c_0P))$. These bounds allow us to apply the same RPE analysis
as in the two-level case, yielding the stated
error and resource scalings.

\begin{remark}[Beyond two levels]
For a fixed nonzero ground-state overlap, the same idea
can apply to more general input states if their energy gaps
allow us to choose a time $t_*$ satisfying
$|g(t_*)|^P=1-\mathcal O(P^{-1})$.
The resulting resources depend on both the evolution
time $t_*$ and the cost of estimating it.
\end{remark}

\section{Numerical simulations}
\label{sec:numerical-simulations}

In this section, we numerically evaluate the performance of the
proposed algorithm by comparing it with QMEGS~\cite{2402.01013},
a conventional sequential phase-estimation method, on a
transverse-field Ising model (TFIM). 
In Sec.~\ref{subsec:numerical-setup}, we describe the simulation
conditions, and in Sec.~\ref{subsec:numerical-results}, we present
the simulation results.

\subsection{Simulation setup}
\label{subsec:numerical-setup}

In this section, we specify the simulation conditions: the
measurement models of the two estimators, the Hamiltonian and the
input state, the settings of the parallel algorithm, the resources
allotted to QMEGS, which are derived from those realized by the
parallel algorithm, and the error metric.
Throughout, we sample measurement outcomes from their probability
distributions rather than simulating the quantum circuits.

\subsubsection{Measurement models}

PAE~\cite{OshioPAE} uses the same GHZ-based parallel structure as
the circuit in Fig.~\ref{fig:circuit-ghz}, with each controlled
evolution replaced by a quantum signal
processing (QSP)~\cite{LowChuang2017,Gilyen2019QSVT,Martyn2021GrandUnification} circuit constructed from the Grover
operator $G_s$ for the survival probability $a_s=|g(s)|^2$,
$s\in\{\tau,2\tau\}$.
The QSP circuit imparts to the ancilla the same phase
$\varphi_s=2(1-2a_s)$ on both eigenstates of
$G_s$~\cite{OshioPAE}, so that the parallel circuit at stage $k$
yields the eigenstate statistics with phase $P_k\varphi_s$, where
$P_k=2^{k-1}$ is the degree of parallelization.
The ideal probabilities of the $+1$ parity outcome in the real-
and imaginary-part readout settings are therefore
\begin{equation}
    \begin{aligned}
        p_{X,k}(s)&=\frac{1+\cos(P_k\varphi_s)}{2},\\
        p_{Y,k}(s)&=\frac{1+\sin(P_k\varphi_s)}{2}.
    \end{aligned}
    \label{eq:numerical-pae-probabilities}
\end{equation}
We sample PAE outcomes directly from these ideal distributions.
The numerical results of Ref.~\cite{OshioPAE} show that suitable
finite QSP degrees make the effect of approximation error on
amplitude-estimation accuracy negligible.
We therefore neglect this error in sampling, while retaining
the finite-degree QSP costs based on Ref.~\cite{OshioPAE}
in the resource count specified below.
For the final RPE readout, we sample the parallel-QPE distributions
in Eqs.~\eqref{eq:x-output-distribution}
and~\eqref{eq:y-output-distribution} at $t=t_*$.

QMEGS~\cite{2402.01013} draws the evolution times $t_n$ at random
from a zero-centered Gaussian distribution of width $T$, truncated
to $|t_n|\leq\sigma T$, and at each $t_n$ runs two independent
Hadamard tests of $e^{\mathrm{i}Ht_n}$, whose outcomes
$X_n,Y_n\in\{-1,+1\}$ obey
\begin{equation}
    \begin{aligned}
        \Pr(X_n=+1\mid t_n)&=\frac{1+\operatorname{Re}g(t_n)}{2},\\
        \Pr(Y_n=+1\mid t_n)&=\frac{1+\operatorname{Im}g(t_n)}{2},
    \end{aligned}
    \label{eq:numerical-qmegs-probabilities}
\end{equation}
so that $\mathbb{E}[X_n+\mathrm{i}Y_n\mid t_n]=g(t_n)$.
From $N$ such outcome pairs, QMEGS constructs
\begin{equation}
    F_N(E)=\left|\frac{1}{N}\sum_{n=1}^{N}
    (X_n+\mathrm{i}Y_n)e^{-\mathrm{i}Et_n}\right|,
    \label{eq:numerical-qmegs-filter}
\end{equation}
which is a Monte Carlo estimate of the Fourier transform of $g(t)$
windowed by the Gaussian distribution of the times, that is, of the
spectral measure of $\ket{\psi}$ convolved with a Gaussian filter.
Each occupied eigenvalue $E_j$ therefore appears in $F_N(E)$ as a
peak of height $c_j$ and width $\Theta(1/T)$, and QMEGS estimates
the energies by searching for these peaks.
The classical search selects $K_{\mathrm Q}$ peaks on a grid
with spacing $q_{\mathrm Q}/T$, excluding a neighborhood of
radius $\alpha/T$ around each selected peak.
Although the optimal parameter values for our setting
are not known, we adopt the parameter settings used in
the numerical experiments of Ref.~\cite{2402.01013}
because our Hamiltonian and overlaps are similar
to those considered there:
$K_{\mathrm Q}=2$, $\alpha=5$, $\sigma=1$, and
$q_{\mathrm Q}=0.05$.
Here $K_{\mathrm Q}$ and $q_{\mathrm Q}$ correspond to $K$ and $q$
in that reference.
To compare the two methods at the same maximum parallelization
degree $P$, we allow up to $P$ independent QMEGS Hadamard-test
circuits to run simultaneously.

\subsubsection{Hamiltonian and input state}

We consider the one-dimensional TFIM on $L=10$ sites,
\begin{equation}
    H_{\mathrm{TFIM}}
    =-J\sum_{j=1}^{L-1}Z_jZ_{j+1}
    -g\sum_{j=1}^{L}X_j,
    \label{eq:numerical-tfim-hamiltonian}
\end{equation}
with $J=1$ and $g=4$, where $X_j$ and $Z_j$ denote the Pauli
operators acting on site $j$.
We compute the spectrum by exact diagonalization and rescale it to the
interval $[-\pi/4,\pi/4]$; all energies and evolution times below
refer to the rescaled Hamiltonian $H$.
The rescaling maps the ground energy to
$E_0=-\pi/4\approx-0.7854$, the first excited energy is
$E_1\approx-0.6694$, and the gap is
\begin{equation}
    \Delta=E_1-E_0\approx0.1160,
    \label{eq:numerical-tfim-energies}
\end{equation}
with $\ket{E_i}=\ket{E_1}$.

The input state is the two-level state of
Eq.~\eqref{eq:two-level-state-complex} supported on the two lowest
eigenstates of $H$, with
\begin{equation}
    c_0=0.60,
    \qquad
    c_i=0.40,
    \label{eq:numerical-overlap-setting}
\end{equation}
so the two-level signal in Eq.~\eqref{eq:two-level-signal} holds
exactly and $q=c_0c_i=0.24$.
As priors constructed from the generated instance, the
estimator receives the gap bounds
$[\Delta_{\min},\Delta_{\max}]=[0.8\Delta,1.2\Delta]
\approx[0.0928,0.1392]$, the overlap bound $q_{\min}=0.20$, and
the interval $I_0$ of Sec.~\ref{subsec:two-level-assumption},
centered at $E_0$ with width $\Delta/4$.

\subsubsection{Settings of the parallel algorithm}

The algorithm runs the two stages analyzed in
Sec.~\ref{sec:main-results}: PAE gap estimation at
$\tau=\pi/(\Delta_{\min}+\Delta_{\max})$
[Eq.~\eqref{eq:gap-fixed-time}] and the RPE readout at
$t_*=2\pi/\widehat\Delta$.
We sweep the maximum degree of parallelization over
\begin{equation}
    P\in\{4,8,16,32,64,128,256,512,1024,2048\},
    \label{eq:numerical-parallel-degrees}
\end{equation}
and write $P=2^{K-1}$, so that both PAE and RPE consist of $K$
stages with $P_k=2^{k-1}$ parallel copies at stage $k$.
The shot allocation follows Ref.~\cite{OshioPAE}: stage $k$ uses
\begin{equation}
    \nu_k
    =\left\lfloor 4.0835(K-k)+18\right\rceil,
    \qquad k=1,\ldots,K,
    \label{eq:numerical-shot-schedule}
\end{equation}
shots for each of the two readout settings.
We use the same allocation for PAE and RPE, and perform one PAE
run for each of $a_\tau$ and $a_{2\tau}$.

The resource count of the PAE stage requires the degrees of the
QSP circuits.
For each readout setting and each stage $k$, we use degrees chosen
so that the approximation error has a negligible effect on the
amplitude-estimation accuracy.
Reference~\cite{OshioPAE} determined such degrees numerically up to
$P=2^{8}$; for the larger stages up to $k=12$
required for $P=2048$, we determined them by the same procedure,
using the code accompanying Ref.~\cite{OshioPAE}:
\begin{equation}
    \begin{aligned}
        &(L_{X,1},\ldots,L_{X,12})\\
        &\quad=(10,12,12,16,16,18,20,20,22,24,24,26),\\[1ex]
        &(L_{Y,1},\ldots,L_{Y,12})\\
        &\quad=(12,14,14,14,16,18,20,20,22,24,24,26).
    \end{aligned}
    \label{eq:numerical-qsp-degrees}
\end{equation}

\subsubsection{Settings of QMEGS}

We determine the resources of QMEGS from the corresponding parallel-QPE
trial, so that the two methods are also compared at the same
Hamiltonian-evolution depth $D_H$ and total Hamiltonian-evolution
time $T_H$ of Sec.~\ref{sec:preliminary}.
For each trial, we take $D_H$ and $T_H$ to be the values realized
by the parallel-QPE trial, set the Gaussian width to $T=D_H$, and
choose the number of samples $N$ subject to
$2\sum_{n=1}^{N}|t_n|\leq T_H$, where the factor of two accounts
for the two Hadamard tests, one for the real part and one for the
imaginary part, performed at each $t_n$.
Since $\sigma=1$, each QMEGS circuit also satisfies
$|t_n|\leq D_H$, so QMEGS uses at most the depth and the total
evolution time of the parallel-QPE trial.

\subsubsection{Error metric}

For both estimators, the reported error is the real difference
$\widehat E_0-E_0$, retaining trials in which QMEGS selects a
wrong peak.
We compute the RMSE over $10$ independent Monte Carlo trials per
setting, with bootstrap $95\%$ confidence intervals.

\subsection{Numerical results}
\label{subsec:numerical-results}

\begin{figure*}[t]
    \centering
    \includegraphics[width=\textwidth]
    {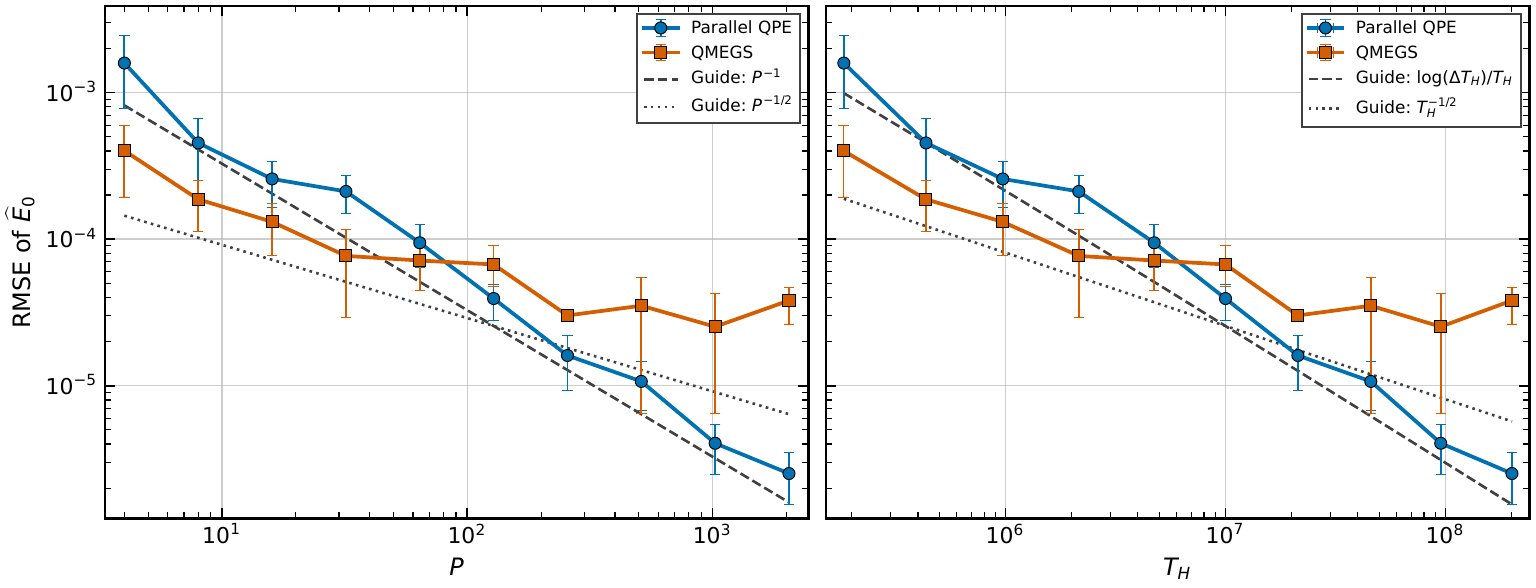}
    \caption{
    Ground-energy RMSE of parallel QPE and QMEGS as a function
    of the maximum degree of parallelization $P$ (left) and the total
    Hamiltonian-evolution time $T_H$ (right).
    Error bars show bootstrap $95\%$ confidence intervals.
    The dashed reference curves are proportional to $P^{-1}$
    and $\log(\Delta T_H)/T_H$, respectively; the dotted curves
    are proportional to $P^{-1/2}$ and $T_H^{-1/2}$.
    }
    \label{fig:numerical-energy-scaling}
\end{figure*}

Figure~\ref{fig:numerical-energy-scaling} shows the ground-energy
RMSE as a function of the maximum degree of parallelization $P$ (left) and
of the total Hamiltonian-evolution time $T_H$ (right).
The RMSE of the parallel estimator follows the $P^{-1}$ reference
line over the entire sweep and, as a function of $T_H$, the
near-Heisenberg reference curve $\log(\Delta T_H)/T_H$, in
agreement with Theorem~\ref{thm:main-ground-energy}.
This input state has excited-state weight $c_i=0.4$, for which
the bound of
Eq.~\eqref{eq:single-round-rmse-regimes-main} confines Heisenberg
scaling to $P\lesssim P_{\mathrm c}=c_0/(1-c_0)=1.5$; estimating the gap removes this restriction, and the $P^{-1}$ scaling
persists up to $P=2048$.

QMEGS, run at the same $D_H$ and $T_H$ as the parallel estimator,
is more accurate at small $P$, and the two estimators cross over
at around $P\simeq10^{2}$ ($T_H\simeq10^{7}$), beyond which the
parallel estimator is more accurate.
We note that QMEGS is run here without the prior information
available to the parallel estimator, namely the bounds on the gap
and the coarse ground-energy interval; a sequential method
adapted to exploit the same prior knowledge could shift the
constant factors, and hence the crossover point, although the
scaling at fixed depth would remain.

\section{Conclusion}
In this work, we studied the parallelization of QPE for ground-state
energy estimation with general input states.
For the class of circuits that apply one parallel layer of controlled
evolutions, we evaluated the quantum Fisher information for the
ground-state energy and identified the conditions under which
parallelization yields a speedup.
When the energy gaps are unknown, the optimal effective QFI for the
ground-state energy grows as $P^2$ only for
$P\lesssim P_{\mathrm c}=c_0/(1-c_0)$ and only linearly beyond it, so
that the speedup is restricted to a degree of parallelization set by
the ground-state overlap.
When the energy gaps are known, by contrast, the optimal QFI for the
ground-state energy grows as $P^2$ for every $P$, independently of
the overlaps.

Motivated by this observation, we proposed a parallel QPE algorithm
for input states supported on two energy levels.
Using the energy gap estimated by PAE, the algorithm selects a
simulation time $t_*$ at which $|g(t_*)|^P\approx1$ and performs phase
estimation at this time, thereby achieving near-Heisenberg scaling
while keeping the circuit depth small.
Specifically, we proved that the algorithm estimates $E_0$ with
additive error $\mathcal{O}(\Delta/(c_0P))$ with probability at least
$1-\delta$, using total Hamiltonian-evolution time
$\mathcal{O}(\Delta^{-1}P\log P\log(2/\delta))$ and depth
$\mathcal{O}(\Delta^{-1}\log P)$.
This guarantee holds even when the input state is not close to the
ground state, and the depth grows only logarithmically with the
inverse target precision.
We further showed that the same error and resource scalings hold when
the input state has total weight $c_{\mathrm{res}}=\mathcal{O}(P^{-1})$ on other
eigenstates (Appendix~\ref{app:residual-weight}).

Several directions remain for future work.
One is to explore whether parallelization can similarly accelerate
other quantum algorithms, and under which conditions.
Another is to improve the constant factors of the proposed algorithm.
In our numerical simulations, QMEGS was more accurate at small $P$,
and the parallel estimator became advantageous only beyond
$P\simeq10^{2}$.
Reducing the constant overheads, for example in the gap-estimation
stage, would lower this crossover point.

\section*{Acknowledgement}
This work is partially supported by JST ASPIRE (Grant Nos. JPMJAP2319 and JPMJAP26A4), JST COI-NEXT (Grant No. JPMJPF2014), JST Moonshot R\&D (Grant No. JPMJMS256J), MEXT Q-LEAP (Grant No. JPMXS0120319794), and JST NEXUS (Grant No. JPMJNX26C6).
K.M. was supported by JSPS KAKENHI (Grant No. 24K16980), and JST CREST (Grant No. JPMJCR24I4).
R.K. is supported by JST SPRING under Grant Number JPMJSP2138.

\bibliographystyle{apsrev4-2}
\bibliography{bib.bib}

\appendix

\section{Implementation costs of controlled Hamiltonian evolution}
\label{app:controlled-evolution-cost}

We explain why controlled and uncontrolled Hamiltonian evolutions
have comparable implementation costs in standard digital simulation.
We compare circuits at the same target simulation accuracy,
allowing auxiliary qubits and unrestricted two-qubit connectivity.
We write $\mathsf{C}(V)$ for the controlled version of a unitary $V$.

For product-formula simulation of a Pauli
Hamiltonian~\cite{Childs2021Trotter}, each nontrivial Pauli rotation
can be written as
$e^{\mathrm{i}\theta Q}=V_Q^\dagger R_z(-2\theta)V_Q$,
where $V_Q$ is a Clifford circuit.
Its controlled version satisfies
\begin{equation}
    \mathsf{C}(e^{\mathrm{i}\theta Q})
    =(I\otimes V_Q^\dagger)
    \mathsf{C}(R_z(-2\theta))
    (I\otimes V_Q).
\end{equation}
Thus only the central rotation requires control.
A controlled $R_z$ gate decomposes into two single-qubit
rotations and two CNOT gates, so the gate count and depth
increase by at most a constant factor when the Pauli rotations
are executed sequentially.
Moreover, for a product-formula approximation $S(t)$,
\begin{equation}
    \bigl\|\mathsf{C}(S(t))
    -\mathsf{C}(e^{\mathrm{i}Ht})\bigr\|
    =\bigl\|S(t)-e^{\mathrm{i}Ht}\bigr\|,
\end{equation}
so adding control requires no additional Trotter steps.
A scalar identity term in $H$ contributes a single phase gate
on the control qubit.

For block-encoding-based simulation~\cite{Gilyen2019QSVT},
let $U_H$ be an $(\alpha,a,0)$-block encoding of $H$.
We introduce one additional block-encoding ancilla $b$ and define
\begin{equation}
    W=
    \left(
    \ket{0}\!\bra{0}_c\otimes X_b
    +\ket{1}\!\bra{1}_c\otimes I_b
    \right)U_H,
\end{equation}
where the two factors act on disjoint registers.
Projecting the $a+1$ block-encoding ancillas onto zero gives
$H_c/\alpha$, where
$H_c:=\ket{1}\!\bra{1}_c\otimes H$.
Thus $W$ block encodes $H_c$ with the same normalization
$\alpha$, and $e^{\mathrm{i}H_ct}$ is the desired controlled
evolution.
The Hamiltonian-simulation construction of
Ref.~\cite{Gilyen2019QSVT} therefore uses the same polynomial
degree and number of block-encoding queries at fixed $t$
and accuracy.
Each query to $W$ adds only a constant number of elementary gates.
A controlled query to $W$ similarly adds a Toffoli gate,
up to single-qubit $X$ gates, to the controlled-$U_H$ access
already required for simulating $H$.
The additional ancilla changes the cost and depth of standard
signal-reflection circuits by at most a constant factor.

These constructions give at most constant-factor overheads
in gate count and circuit depth, apart from constant additive
costs.
They support our convention of assigning the same evolution
time $|t|$ to controlled and uncontrolled evolutions in
$T_H$ and $D_H$.

\section{Effective quantum Fisher information for a single parallel layer}
\label{app:single-round-qfi}

This appendix proves the statements quoted in
Sec.~\ref{subsec:single-round-qfi} in four steps.
First, we derive the QFIM of the single-round parallel circuit with
respect to the occupied energies and the overlaps, obtaining
Eq.~\eqref{eq:qfim-decomposition-main} as its energy block.
Second, we evaluate the effective QFI $J_{\mathrm{eff}}$ defined
in Eq.~\eqref{eq:effective-qfi-main} by eliminating the occupied
excited energies and the overlaps as nuisance parameters.
Third, we maximize $J_{\mathrm{eff}}$ over the allowed ancilla
preparations and controls, proving
Eq.~\eqref{eq:single-round-qfi-bound-main} and that it is attained
by $C_p=\ket{1}\!\bra{1}_{A_p}$ and the ancilla state in
Eq.~\eqref{eq:optimal-cat-state-main}.
Fourth, we treat the amplitude phases $\zeta_\ell$, which we fixed in
Sec.~\ref{subsec:single-round-qfi} for simplicity, as additional
unknown parameters and show that both the crossover at
$P\simeq P_{\mathrm c}$ for unknown gaps and
Eq.~\eqref{eq:qfi-known-gaps} for known gaps remain unchanged.

\subsection{Derivation of Eq.~\eqref{eq:qfim-decomposition-main}}
We begin by computing the QFIM of the output state in
Eq.~\eqref{eq:single-round-output-state} with respect to
$\boldsymbol E=(E_0,\ldots,E_{L-1})^{\mathsf T}$ and the independent
overlaps
\begin{equation}
    \boldsymbol \omega:=(c_1,\ldots,c_{L-1})^{\mathsf T},
    \qquad
    c_0=1-\sum_{a=1}^{L-1}c_a.
    \label{eq:independent-overlap-weights-app}
\end{equation}

To compute this QFIM, we first calculate the output state
$\ket{\Phi}$ in
Eq.~\eqref{eq:single-round-output-state} explicitly and show that it
takes the form of Eq.~\eqref{eq:mean-gap-state-main}, in which the
energies enter only through the mean energy $\overline E$ and the
gaps $\Delta_\ell$.
Because the controlled queries in Eq.~\eqref{eq:single-round-unitary}
commute, $\Phi$ can be written as
\begin{equation}
    \begin{aligned}
        \ket{\Phi}
        &=
        \exp\!\left(
        \mathrm{i}\sum_{\ell=0}^{L-1}E_\ell G_\ell
        \right)
        \left(\ket{\chi}_A\otimes\ket{\psi}^{\otimes P}\right),\\
        G_\ell
        &:=
        t\sum_{p=1}^{P}
        C_p\otimes
        \ket{E_\ell}\!\bra{E_\ell}_{S_p},
    \end{aligned}
    \label{eq:single-round-generators-app}
\end{equation}
whose Hermitian generators $G_\ell$ mutually commute.
Here we used $\mathcal U=\exp(\mathrm{i}\sum_{j=0}^{2^n-1}E_jG_j)$, with
$G_j$ defined in the same way for all $j$, and
$G_j(\ket{\chi}_A\otimes\ket{\psi}^{\otimes P})=0$ for $j\geq L$
because $\alpha_j=0$.
Writing $E_\ell=\overline E+\Delta_\ell-\sum_{m=0}^{L-1}c_m\Delta_m$
with $\Delta_0:=0$, we obtain
\[
    \sum_{\ell=0}^{L-1}E_\ell G_\ell
    =t\overline E K
    +\sum_{\ell=1}^{L-1}\Delta_\ell\left(G_\ell-c_\ell tK\right)
    =t\overline E K
    +t\sum_{\ell=1}^{L-1}\Delta_\ell\widetilde G_\ell.
\]
The first equality uses
$\sum_{\ell=0}^{L-1}G_\ell=t\sum_{p=1}^{P}C_p\otimes\Pi_{S_p}$, where
$\Pi:=\sum_{\ell=0}^{L-1}\ket{E_\ell}\!\bra{E_\ell}$ is the projector
onto the occupied eigenstates; since $\alpha_j=0$ for $j\geq L$ in
Eq.~\eqref{eq:general-input-state}, $\Pi\ket{\psi}=\ket{\psi}$, and
since $\Pi_{S_p}$ commutes with every $G_m$, we may replace
$\Pi_{S_p}$ by $I$ when the exponential acts on
$\ket{\chi}_A\otimes\ket{\psi}^{\otimes P}$, which gives $tK$.
The second equality uses $G_\ell-c_\ell tK=t\widetilde G_\ell$, which
follows from Eq.~\eqref{eq:control-count-main}.
Since $K$ and $\widetilde G_\ell$ mutually commute, the exponential
factorizes, and applying it to
$\ket{\chi}_A\otimes\ket{\psi}^{\otimes P}$ gives
Eq.~\eqref{eq:mean-gap-state-main}.

Next, we define the QFIM with respect to both the energies and
the overlaps.
For the pure output state $\ket{\Phi}$ in
Eq.~\eqref{eq:single-round-output-state}, its entries are
\begin{equation}
    \begin{aligned}
        \mathcal J_{xy}
        ={}&4\operatorname{Re}\!\big[
        \langle\partial_x\Phi
        |\partial_y\Phi\rangle\\
        &-\langle\partial_x\Phi
        |\Phi\rangle
        \langle\Phi
        |\partial_y\Phi\rangle
        \big],
    \end{aligned}
    \label{eq:pure-qfim-general-app}
\end{equation}
where $x$ and $y$ denote components of
$(\boldsymbol E,\boldsymbol \omega)$ and
$\partial_x:=\partial/\partial x$.
We define the energy, overlap, and cross blocks by
\[
    J_{\ell m}:=\mathcal J_{E_\ell E_m},
    \qquad
    J^{\omega\omega}_{ab}:=\mathcal J_{\omega_a \omega_b},
    \qquad
    J^{E\omega}_{\ell a}:=\mathcal J_{E_\ell \omega_a}.
\]

We first compute the energy block $J$.
For the energy derivatives,
$\partial_{E_\ell}\ket{\Phi}
=\mathrm{i}G_\ell\ket{\Phi}$.
Since the Hermitian generators commute,
Eq.~\eqref{eq:pure-qfim-general-app} gives
\begin{equation}
    J_{\ell m}=4\operatorname{Cov}(G_\ell,G_m),
    \label{eq:pure-qfim-covariance-app}
\end{equation}
where
$\operatorname{Cov}(G_\ell,G_m)
:=\langle G_\ell G_m\rangle
-\langle G_\ell\rangle\langle G_m\rangle$,
and $\langle G_\ell\rangle$ and $\langle G_\ell G_m\rangle$
are evaluated in the input state
$\ket{\chi}_A\otimes\ket{\psi}^{\otimes P}$.

To obtain the energy block $J$ of the QFIM from
Eq.~\eqref{eq:pure-qfim-covariance-app}, we evaluate 
$\langle G_\ell\rangle$ and $\langle G_\ell G_m\rangle$ on its
right-hand side.
Defining $q_p:=\bra{\chi}C_p\ket{\chi}$,
$\mu:=\langle K\rangle_\chi=\sum_{p=1}^{P}q_p$, and
$\sigma_K^2:=\operatorname{Var}_{\chi}(K)$, we rewrite $b$ and $v$
in Eq.~\eqref{eq:b-v-definitions-main} as
\begin{equation}
    b=t^2\mu,
    \qquad
    v=t^2\sigma_K^2.
    \label{eq:b-v-definitions-app}
\end{equation}
Because each system register is prepared in $\ket{\psi}$ and
$\bra{\psi}\!\left(\ket{E_\ell}\!\bra{E_\ell}\right)\!\ket{\psi}
=c_\ell$, $\langle G_\ell\rangle$ is
\begin{equation}
    \langle G_\ell\rangle
    =t\sum_{p=1}^{P}q_p\,c_\ell
    =\frac{b}{t}\,c_\ell.
    \label{eq:generator-first-moment-app}
\end{equation}
For $\langle G_\ell G_m\rangle$, we separate the terms with $p=p'$ from those
with $p\neq p'$: on the same register,
$\ket{E_\ell}\!\langle E_\ell \mid E_m\rangle\!\bra{E_m}
=\delta_{\ell m}\ket{E_\ell}\!\bra{E_\ell}$ and $C_p^2=C_p$, whereas
on different registers the product input state factorizes the
expectation values.
Hence
\begin{equation}
    \begin{aligned}
        \langle G_\ell G_m\rangle
        &=t^2\delta_{\ell m}c_\ell\sum_{p=1}^{P}q_p
        +t^2c_\ell c_m\!\!\sum_{p\neq p'}\!\!
        \langle C_pC_{p'}\rangle_\chi\\
        &=b\,\delta_{\ell m}c_\ell
        +t^2\!\left(\langle K^2\rangle_\chi-\mu\right)c_\ell c_m,
    \end{aligned}
    \label{eq:generator-second-moment-app}
\end{equation}
where the second line uses
$\sum_{p\neq p'}\langle C_pC_{p'}\rangle_\chi
=\langle K^2\rangle_\chi-\sum_{p=1}^{P}\langle C_p^2\rangle_\chi
=\langle K^2\rangle_\chi-\mu$.
Subtracting
$\langle G_\ell\rangle\langle G_m\rangle=t^2\mu^2c_\ell c_m$ and using
$t^2(\langle K^2\rangle_\chi-\mu^2)=v$ then gives
\begin{equation}
    \operatorname{Cov}(G_\ell,G_m)
    =
    b\,\delta_{\ell m}c_\ell
    +(v-b)c_\ell c_m.
    \label{eq:generator-covariance-app}
\end{equation}
Writing $\boldsymbol c:=(c_0,\ldots,c_{L-1})^{\mathsf T}$ and
$D_c:=\operatorname{diag}(c_0,\ldots,c_{L-1})$,
Eqs.~\eqref{eq:pure-qfim-covariance-app}
and~\eqref{eq:generator-covariance-app} give the energy block in
matrix form,
\begin{equation}
    J
    =
    4\left[
    b(D_c-\boldsymbol c\boldsymbol c^{\mathsf T})
    +v\boldsymbol c\boldsymbol c^{\mathsf T}
    \right],
    \label{eq:qfim-decomposition-app}
\end{equation}
which proves Eq.~\eqref{eq:qfim-decomposition-main}.

We next calculate the overlap and energy--overlap cross blocks.
Since $\omega_a=c_a$ and $c_0=1-\sum_{a=1}^{L-1}c_a$,
differentiating the input state in
Eq.~\eqref{eq:general-input-state} while keeping
$\arg(\alpha_\ell)$ fixed for $\ell=0,\ldots,L-1$ gives
\begin{equation}
    \ket{\partial_{\omega_a}\psi}
    =
    \frac12\left(
    \frac{\alpha_a}{c_a}\ket{E_a}
    -
    \frac{\alpha_0}{c_0}\ket{E_0}
    \right).
    \label{eq:overlap-derivative-app}
\end{equation}
Using $|\alpha_\ell|^2=c_\ell$, we obtain
\begin{equation}
    \begin{aligned}
        \langle\psi|\partial_{\omega_a}\psi\rangle
        &=0,\\
        \langle\partial_{\omega_a}\psi
        |\partial_{\omega_b}\psi\rangle
        &=
        \frac14\left(
        \frac{\delta_{ab}}{c_a}+\frac1{c_0}
        \right).
    \end{aligned}
    \label{eq:overlap-inner-products-app}
\end{equation}
For the product input $\ket{\psi}^{\otimes P}$, terms with
derivatives on different copies vanish by
$\langle\psi|\partial_{\omega_a}\psi\rangle=0$.
Hence
\begin{equation}
    \begin{aligned}
        \langle\Phi
        |\partial_{\omega_a}\Phi\rangle
        &=0,\\
        \langle\partial_{\omega_a}\Phi
        |\partial_{\omega_b}\Phi\rangle
        &=
        \frac{P}{4}\left(
        \frac{\delta_{ab}}{c_a}+\frac1{c_0}
        \right).
    \end{aligned}
    \label{eq:overlap-output-inner-products-app}
\end{equation}
Substituting Eq.~\eqref{eq:overlap-output-inner-products-app} into
Eq.~\eqref{eq:pure-qfim-general-app} gives the overlap block
$J^{\omega\omega}_{ab}=P\left(\delta_{ab}/c_a+1/c_0\right)$.

For the energy--overlap cross block, we follow the same
procedure as for the overlap block.
Equation~\eqref{eq:overlap-derivative-app} gives
\[
    \bra{\psi}
    \ket{E_\ell}\!\bra{E_\ell}
    \ket{\partial_{\omega_a}\psi}
    =
    \frac12(\delta_{\ell a}-\delta_{\ell0}).
\]
Using the generators in
Eq.~\eqref{eq:single-round-generators-app} and the product input
state, we therefore find
\begin{equation}
    \langle\partial_{E_\ell}\Phi
    |\partial_{\omega_a}\Phi\rangle
    =
    -\frac{\mathrm{i}t\mu}{2}
    (\delta_{\ell a}-\delta_{\ell0}).
    \label{eq:energy-overlap-inner-product-app}
\end{equation}
Since this expression is purely imaginary and
$\langle\Phi
|\partial_{\omega_a}\Phi\rangle=0$,
taking the real part in
Eq.~\eqref{eq:pure-qfim-general-app} gives
$J^{E\omega}_{\ell a}=0$.

Combining these results, we obtain the full QFIM
\begin{equation}
    \begin{aligned}
        \mathcal J
        &=
        \begin{pmatrix}
            J&0\\
            0&J^{\omega\omega}
        \end{pmatrix},\\
        J^{\omega\omega}_{ab}
        &=
        P\left(
        \frac{\delta_{ab}}{c_a}+\frac1{c_0}
        \right),
    \end{aligned}
    \label{eq:full-qfim-decomposition-app}
\end{equation}
where $J$ is the energy block in
Eq.~\eqref{eq:qfim-decomposition-app}.

\subsection{Derivation of Eq.~\eqref{eq:effective-qfi-main}}
We next evaluate the effective QFI for estimating $E_0$ when both
the occupied excited energies and the overlaps are unknown.
Let $e=(1,\ldots,L-1)$ label the occupied excited energies, and
collect the nuisance parameters into
\[
    \boldsymbol\eta
    :=
    \begin{pmatrix}
        \boldsymbol E_e\\
        \boldsymbol \omega
    \end{pmatrix},
    \qquad
    \boldsymbol E_e
    :=(E_1,\ldots,E_{L-1})^{\mathsf T}.
\]
Since the energy--overlap cross block vanishes,
Eq.~\eqref{eq:full-qfim-decomposition-app} gives
\begin{equation}
    \begin{aligned}
        \mathcal J_{0\eta}
        &=
        \begin{pmatrix}
            J_{0e}&\boldsymbol 0^{\mathsf T}
        \end{pmatrix},\\
        \mathcal J_{\eta\eta}
        &=
        \begin{pmatrix}
            J_{ee}&0\\
            0&J^{\omega\omega}
        \end{pmatrix},
    \end{aligned}
    \label{eq:full-nuisance-blocks-app}
\end{equation}
with $\mathcal J_{00}=J_{00}$.
The Moore--Penrose inverse acts separately on the two diagonal
blocks, so
\[
    \mathcal J_{\eta\eta}^{+}
    =
    \begin{pmatrix}
        J_{ee}^{+}&0\\
        0&(J^{\omega\omega})^{+}
    \end{pmatrix}.
\]
Consequently, the effective QFI is
\begin{equation}
    \begin{aligned}
        J_{\mathrm{eff}}
        &:=
        \mathcal J_{00}
        -\mathcal J_{0\eta}
         \mathcal J_{\eta\eta}^{+}
         \mathcal J_{\eta0}\\
        &=J_{00}-J_{0e}J_{ee}^{+}J_{e0},
    \end{aligned}
    \label{eq:schur-definition-app}
\end{equation}
which, when $\mathcal J$ is invertible, equals the reciprocal of
the $(0,0)$ entry of $\mathcal J^{-1}$ by the block-inverse formula,
namely $J_{\mathrm{eff}}$ in Eq.~\eqref{eq:effective-qfi-main}.

To prove Eq.~\eqref{eq:effective-qfi-main}, we compute
$J_{\mathrm{eff}}$ in Eq.~\eqref{eq:schur-definition-app} explicitly. Writing $s:=1-c_0$,
$\boldsymbol \omega:=(c_1,\ldots,c_{L-1})^{\mathsf T}$,
$D_e:=\operatorname{diag}(c_1,\ldots,c_{L-1})$, and
$\boldsymbol 1_e$ for the $(L-1)$-component all-ones vector,
we obtain the blocks entering Eq.~\eqref{eq:schur-definition-app}
from Eq.~\eqref{eq:qfim-decomposition-app} as
\begin{equation}
    \begin{aligned}
        J_{00}&=4\left[bc_0+(v-b)c_0^2\right],\\
        J_{e0}&=J_{0e}^{\mathsf T}
        =4(v-b)c_0\boldsymbol \omega,\\
        J_{ee}&=4\left[bD_e
        +(v-b)\boldsymbol \omega\boldsymbol \omega^{\mathsf T}\right].
    \end{aligned}
    \label{eq:qfim-block-entries-app}
\end{equation}
Since $\mathcal J$ is invertible if $b>0$ and $v>0$ but singular if
$b=0$ or $v=0$, we treat the two cases separately: we first assume
$b>0$ and $v>0$, and then show that $J_{\mathrm{eff}}=0$ if
$b=0$ or $v=0$, which agrees with the limit $b\to0$ or $v\to0$ of
$J_{\mathrm{eff}}$ obtained for $b>0$ and $v>0$.
Then $J_{ee}$ is invertible, and the Sherman--Morrison formula with
$D_e^{-1}\boldsymbol \omega=\boldsymbol 1_e$ and
$\boldsymbol \omega^{\mathsf T}D_e^{-1}\boldsymbol \omega=s$ gives
\begin{equation}
    J_{ee}^{+}=J_{ee}^{-1}
    =\frac{1}{4b}
    \left[
    D_e^{-1}
    -\frac{v-b}{bc_0+vs}\,
    \boldsymbol 1_e\boldsymbol 1_e^{\mathsf T}
    \right],
    \label{eq:jee-inverse-app}
\end{equation}
where the denominator uses $b+(v-b)s=bc_0+vs>0$.
Using $\boldsymbol \omega^{\mathsf T}\boldsymbol 1_e=s$, the term
$J_{0e}J_{ee}^{+}J_{e0}$ in Eq.~\eqref{eq:schur-definition-app}
evaluates to
\begin{equation}
    \begin{aligned}
        J_{0e}J_{ee}^{+}J_{e0}
        &=\frac{4(v-b)^2c_0^2}{b}
        \left[s-\frac{(v-b)s^2}{bc_0+vs}\right]\\
        &=\frac{4(v-b)^2c_0^2\,s}{bc_0+vs},
    \end{aligned}
    \label{eq:schur-cross-term-app}
\end{equation}
where the bracket simplifies to $bs/(bc_0+vs)$ by $c_0+s=1$.
Subtracting Eq.~\eqref{eq:schur-cross-term-app} from $J_{00}$ and
factoring out $4c_0/(bc_0+vs)$ leaves the numerator
$\left[b+(v-b)c_0\right](bc_0+vs)-(v-b)^2c_0s$,
which expands to $bv$ using $c_0+s=1$.
Hence
\begin{equation}
    J_{\mathrm{eff}}
    =\frac{4c_0bv}{bc_0+vs}
    =
    \frac{4}{
    \dfrac{1-c_0}{c_0b}+\dfrac{1}{v}
    },
    \label{eq:effective-qfi-exact-app}
\end{equation}
which proves Eq.~\eqref{eq:effective-qfi-main} when both the
occupied excited energies and the overlaps are treated as
unknown nuisance parameters.

The derivation above assumes $b>0$ and $v>0$.
For the remaining cases $b=0$ or $v=0$, we verify directly from
Eq.~\eqref{eq:schur-definition-app} that the effective QFI is zero,
as given by the continuous extension of
Eq.~\eqref{eq:effective-qfi-exact-app}.
Indeed, $b=0$ implies either $t=0$ or $K\ket{\chi}=0$,
where the latter follows from the positivity of $K$.
In both cases, $v=0$ and the energy block satisfies $J=0$.
For $v=0$ and $b>0$, let $\boldsymbol1$ denote the
$L$-component all-ones vector.
The identity $J\boldsymbol1=0$ gives
$J_{e0}=-J_{ee}\boldsymbol 1_e$ and
$J_{00}=\boldsymbol 1_e^{\mathsf T}J_{ee}\boldsymbol 1_e$, so
\[
    J_{0e}J_{ee}^{+}J_{e0}
    =
    \boldsymbol 1_e^{\mathsf T}
    J_{ee}J_{ee}^{+}J_{ee}
    \boldsymbol 1_e
    =J_{00}.
\]
Thus, the Schur complement vanishes in this case.

\subsection{Derivation of Eq.~\eqref{eq:single-round-qfi-bound-main}}
Finally, we maximize $J_{\mathrm{eff}}$ over the allowed ancilla
preparations and controls and prove
Eq.~\eqref{eq:single-round-qfi-bound-main}.
The optimization proceeds in three steps: we characterize the
attainable pairs $(b,v)$, reduce the problem to a single variable, and
solve the resulting one-dimensional maximization explicitly.

First, we bound the attainable $(b,v)$.
By Eq.~\eqref{eq:b-v-definitions-app}, $b=t^2\mu$ and $v=t^2\sigma_K^2$.
Because the spectrum of $K$ lies in $[0,P]$, we have $0\leq\mu\leq P$,
and the Bhatia--Davis inequality gives
\begin{equation}
    \sigma_K^2\leq\mu(P-\mu).
    \label{eq:control-variance-bound-app}
\end{equation}
Since Eq.~\eqref{eq:effective-qfi-exact-app} is monotonically
nondecreasing in both $b$ and $v$, and
$(1-c_0)/c_0=1/P_{\mathrm c}$ by the definition of $P_{\mathrm c}$
in Sec.~\ref{subsec:qfi-unknown-energies}, every admissible choice of
$\ket{\chi}$ and $\{C_p\}$ satisfies
\begin{equation}
    \begin{aligned}
        J_{\mathrm{eff}}
        &\leq
        \frac{4}{\dfrac{1}{P_{\mathrm c}t^2\mu}
        +\dfrac{1}{t^2\mu(P-\mu)}}\\
        &=\frac{4t^2\mu(P-\mu)}{(P-\mu)/P_{\mathrm c}+1}
        =:F(\mu).
    \end{aligned}
    \label{eq:qfi-mu-bound-app}
\end{equation}

Second, the Bhatia--Davis bound in
Eq.~\eqref{eq:control-variance-bound-app} is attained for every
fixed $\mu$ by a superposition of $\ket{0}^{\otimes P}$ and
$\ket{1}^{\otimes P}$.
For $\mu\in(0,P)$, take the standard single-qubit controls
$C_p=\ket{1}\!\bra{1}_{A_p}$ and
\begin{equation}
    \ket{\chi}_A
    =
    \sqrt{1-\frac{\mu}{P}}\ket{0}^{\otimes P}
    +
    \sqrt{\frac{\mu}{P}}\ket{1}^{\otimes P}.
    \label{eq:biased-cat-state-app}
\end{equation}
In this state, $K$ takes only the values $0$ and $P$, with
$\Pr(K=P)=\mu/P$, so
$\langle K\rangle_\chi=P\cdot\mu/P=\mu$ and
$\operatorname{Var}_\chi(K)=P^2(\mu/P)(1-\mu/P)=\mu(P-\mu)$,
saturating Eq.~\eqref{eq:control-variance-bound-app}.
Therefore
\begin{equation}
    \max_{\ket{\chi},\{C_p\}}J_{\mathrm{eff}}
    =\max_{0\leq\mu\leq P}F(\mu).
    \label{eq:qfi-reduction-to-mu-app}
\end{equation}

Third, we maximize $F$.
Since $F(0)=F(P)=0$ while $F>0$ on $(0,P)$, the maximum is attained at
an interior stationary point.
Changing variables to $x:=P-\mu$,
\begin{equation}
    \frac{\dif F}{\dif x}
    =4t^2\,
    \frac{P-2x-x^2/P_{\mathrm c}}{(x/P_{\mathrm c}+1)^2},
    \label{eq:qfi-mu-stationarity-app}
\end{equation}
whose numerator is strictly decreasing for $x\geq0$, positive at
$x=0$, and negative at $x=P$.
Hence $F$ has a unique interior stationary point, the global maximum,
at the positive root of $x^2+2P_{\mathrm c}x-P_{\mathrm c}P=0$,
\begin{equation}
    x^*=P_{\mathrm c}\left(\sqrt{1+P/P_{\mathrm c}}-1\right).
    \label{eq:qfi-optimal-x-app}
\end{equation}
Writing $S:=\sqrt{1+P/P_{\mathrm c}}$ and using
$P/P_{\mathrm c}=(S-1)(S+1)$, we obtain $p_{\mathrm{opt}}$ in
Eq.~\eqref{eq:optimal-cat-state-main} as the weight $\mu/P$ in
Eq.~\eqref{eq:biased-cat-state-app} at $\mu=P-x^*$:
\begin{equation}
    p_{\mathrm{opt}}
    =1-\frac{x^*}{P}
    =\frac{\sqrt{1+P/P_{\mathrm c}}}{1+\sqrt{1+P/P_{\mathrm c}}}.
    \label{eq:optimal-cat-weight-app}
\end{equation}
To obtain the maximum $J_P^*$ in
Eq.~\eqref{eq:single-round-qfi-bound-main},
we evaluate $F$ at the maximizing point $\mu^*$.
At this point, $x^*/P_{\mathrm c}+1=S$ and
$\mu^*=P-x^*=P_{\mathrm c}S(S-1)$, so
\begin{equation}
    \begin{aligned}
        J_P^*
        =F(\mu^*)
        &=\frac{4t^2\mu^*x^*}{x^*/P_{\mathrm c}+1}
        =4t^2P_{\mathrm c}^2(S-1)^2\\
        &=
        \frac{4P^2t^2}{
        \left(1+\sqrt{1+P/P_{\mathrm c}}\right)^2
        },
    \end{aligned}
    \label{eq:optimized-effective-qfi-app}
\end{equation}
where the last equality uses $P_{\mathrm c}(S-1)=P/(S+1)$.

\subsection{Effective QFI with unknown amplitude phases}
\label{subsec:unknown-amplitude-phases-app}
To show that fixing the amplitude phases $\zeta_\ell$ in
Sec.~\ref{subsec:single-round-qfi} does not affect its conclusions,
we here treat them as additional unknown parameters and derive the
results stated in Sec.~\ref{subsec:qfi-known-gaps}.
We first compute the blocks of the QFIM that involve the amplitude
phases, then compute the effective QFI for $E_0$ with the amplitude
phases included as additional nuisance parameters, and maximize it as
above, which gives $P^2t^2/(1+P/P_{\mathrm c})$ in place of the bound
in Eq.~\eqref{eq:single-round-qfi-bound-main}.
We then show that Eq.~\eqref{eq:qfi-known-gaps} for known gaps
remains unchanged.

To compute the blocks involving the amplitude phases, we first rewrite
the output state so that its dependence on the amplitude phases is
explicit.
Since $\alpha_\ell=\sqrt{c_\ell}\,e^{\mathrm{i}\zeta_\ell}$, the input
state is
\begin{equation}
    \ket{\psi}=D_{\boldsymbol\zeta}\ket{\psi_0},
    \qquad
    \ket{\psi_0}:=\sum_{\ell=0}^{L-1}\sqrt{c_\ell}\ket{E_\ell},
    \label{eq:amplitude-phase-separation-app}
\end{equation}
where
$D_{\boldsymbol\zeta}:=\sum_{\ell=0}^{L-1}e^{\mathrm{i}\zeta_\ell}
\ket{E_\ell}\!\bra{E_\ell}+\sum_{j\geq L}\ket{E_j}\!\bra{E_j}$.
Since $D_{\boldsymbol\zeta}$ is diagonal in the eigenbasis of $H$, it
commutes with $\mathcal U$, and hence
\begin{equation}
    \ket{\Phi}
    =\left(I_A\otimes D_{\boldsymbol\zeta}^{\otimes P}\right)
    \mathcal U
    \left(\ket{\chi}_A\otimes\ket{\psi_0}^{\otimes P}\right).
    \label{eq:amplitude-phase-output-app}
\end{equation}

We now compute the energy--amplitude-phase block
$J^{E\zeta}_{\ell m}:=\mathcal J_{E_\ell\zeta_m}$ and the
amplitude-phase block
$J^{\zeta\zeta}_{\ell m}:=\mathcal J_{\zeta_\ell\zeta_m}$ of the QFIM.
Differentiating Eq.~\eqref{eq:amplitude-phase-output-app} with respect
to $\zeta_m$ gives
\begin{equation}
    \partial_{\zeta_m}\ket{\Phi}
    =\mathrm{i}N_m\ket{\Phi},
    \qquad
    N_m:=\sum_{p=1}^{P}I_A\otimes\ket{E_m}\!\bra{E_m}_{S_p}.
    \label{eq:amplitude-phase-generator-app}
\end{equation}
Since the Hermitian operators $N_m$ commute with each other and with
every $G_\ell$, Eq.~\eqref{eq:pure-qfim-general-app} gives, as in
Eq.~\eqref{eq:pure-qfim-covariance-app},
\begin{equation}
    J^{E\zeta}_{\ell m}=4\operatorname{Cov}(G_\ell,N_m),
    \qquad
    J^{\zeta\zeta}_{\ell m}=4\operatorname{Cov}(N_\ell,N_m),
\end{equation}
where the expectation values are taken in
$\ket{\chi}_A\otimes\ket{\psi}^{\otimes P}$.
Separating the terms with $p=p'$ from those with $p\neq p'$ as in
Eq.~\eqref{eq:generator-second-moment-app}, we obtain
\begin{equation}
    \begin{aligned}
        \langle G_\ell N_m\rangle
        &=\frac{b}{t}\left[\delta_{\ell m}c_\ell+(P-1)c_\ell c_m\right],\\
        \langle N_\ell N_m\rangle
        &=P\left[\delta_{\ell m}c_\ell+(P-1)c_\ell c_m\right],
    \end{aligned}
\end{equation}
and, with $\langle G_\ell\rangle=(b/t)c_\ell$ and
$\langle N_m\rangle=Pc_m$,
\begin{equation}
    J^{E\zeta}=\frac{4b}{t}\left(D_c-\boldsymbol c\boldsymbol c^{\mathsf T}\right),
    \qquad
    J^{\zeta\zeta}=4P\left(D_c-\boldsymbol c\boldsymbol c^{\mathsf T}\right).
    \label{eq:amplitude-phase-blocks-app}
\end{equation}

We next compute the overlap--amplitude-phase block
$\mathcal J_{\omega_a\zeta_m}$ and show that it vanishes.
Equation~\eqref{eq:overlap-derivative-app} gives
\begin{equation}
    \bra{\partial_{\omega_a}\psi}\ket{E_m}\!\bra{E_m}\ket{\psi}
    =\frac12(\delta_{am}-\delta_{m0}),
    \qquad
    \langle\partial_{\omega_a}\psi|\psi\rangle=0.
\end{equation}
Since $N_m$ commutes with $\mathcal U$, and terms in which the
derivative and $\ket{E_m}\!\bra{E_m}$ act on different copies vanish
by $\langle\partial_{\omega_a}\psi|\psi\rangle=0$, we obtain
\begin{equation}
    \langle\partial_{\omega_a}\Phi
    |\partial_{\zeta_m}\Phi\rangle
    =\mathrm{i}\sum_{p=1}^{P}
    \bra{\partial_{\omega_a}\psi}\ket{E_m}\!\bra{E_m}\ket{\psi}
    =\frac{\mathrm{i}P}{2}(\delta_{am}-\delta_{m0}),
\end{equation}
which is purely imaginary.
Together with
$\langle\Phi|\partial_{\omega_a}\Phi\rangle=0$,
Eq.~\eqref{eq:pure-qfim-general-app} gives
$\mathcal J_{\omega_a\zeta_m}=0$.

We next compute the effective QFI for $E_0$ with the amplitude phases
included as additional nuisance parameters.
As before, the overlaps are decoupled from the other parameters and do
not contribute.
By the quotient property of Schur complements, the remaining nuisance
parameters can be eliminated in any order, and we first take the Schur
complement with respect to the amplitude phases.
The block $J^{\zeta\zeta}$ is singular because
$(D_c-\boldsymbol c\boldsymbol c^{\mathsf T})\boldsymbol 1=\boldsymbol 0$:
shifting all $\zeta_\ell$ by the same amount changes only the global
phase of the input state, which is unobservable.
Using the Moore--Penrose inverse, which removes this direction,
together with its defining property $AA^{+}A=A$ and $b/t^2=\mu$, we
obtain
\begin{equation}
    \begin{aligned}
        J-J^{E\zeta}\left(J^{\zeta\zeta}\right)^{+}J^{\zeta E}
        &=J-\frac{4b^2}{t^2P}
        \left(D_c-\boldsymbol c\boldsymbol c^{\mathsf T}\right)\\
        &=4\big[v\,\boldsymbol c\boldsymbol c^{\mathsf T}
        +b'(D_c-\boldsymbol c\boldsymbol c^{\mathsf T})\big],
    \end{aligned}
    \label{eq:amplitude-phase-reduced-energy-block-app}
\end{equation}
where
\begin{equation}
    b':=b\left(1-\frac{\mu}{P}\right)=\frac{t^2\mu(P-\mu)}{P}.
\end{equation}
This has the same form as Eq.~\eqref{eq:qfim-decomposition-app} with
$b$ replaced by $b'$, so eliminating the excited energies as in
Eqs.~\eqref{eq:schur-definition-app}--\eqref{eq:effective-qfi-exact-app}
gives
\begin{equation}
    J_{\mathrm{eff}}
    =\frac{4}{\dfrac{1-c_0}{c_0b'}+\dfrac{1}{v}}.
\end{equation}

Finally, we maximize this effective QFI.
Equation~\eqref{eq:control-variance-bound-app} gives
$v\leq t^2\mu(P-\mu)=Pb'$, and $\mu(P-\mu)\leq P^2/4$ gives
$b'\leq Pt^2/4$.
Since $J_{\mathrm{eff}}$ is nondecreasing in $v$,
\begin{equation}
    J_{\mathrm{eff}}
    \leq\frac{4b'}{1/P_{\mathrm c}+1/P}
    \leq\frac{P^2t^2}{1+P/P_{\mathrm c}},
    \label{eq:unknown-amplitude-phase-qfi-bound-app}
\end{equation}
with equality for $C_p=\ket{1}\!\bra{1}_{A_p}$ and the GHZ state,
that is, Eq.~\eqref{eq:biased-cat-state-app} with $\mu=P/2$.
Writing $x:=P/P_{\mathrm c}$, the ratio of $J_P^*$ to this value is
$4(1+x)/(1+\sqrt{1+x})^2\in[1,4)$, so the crossover at
$P\simeq P_{\mathrm c}$ is unchanged.
When the relative gaps are known, the direction of $E_0$ in the
energy space is $\boldsymbol 1$, and
$(D_c-\boldsymbol c\boldsymbol c^{\mathsf T})\boldsymbol 1=\boldsymbol 0$
gives
$\boldsymbol 1^{\mathsf T}J^{E\zeta}=\boldsymbol 0^{\mathsf T}$; hence
the amplitude phases do not affect Eq.~\eqref{eq:qfi-known-gaps}.

\section{Gap estimation from a known gap interval}
\label{app:gap-estimation-success-event}

In this appendix, we construct the gap estimator $\widehat\Delta$ of
Eq.~\eqref{eq:gap-estimator} from the prior knowledge of
Sec.~\ref{subsec:two-level-assumption}, prove the additive error
bound quoted in Eq.~\eqref{eq:gap-additive-scaling}, and bound the
Hamiltonian-evolution time and depth of PAE used in
Sec.~\ref{subsec:estimated-revival}.
We proceed in six steps.
First, we construct the oracle from which PAE estimates the survival
probabilities $a_\tau$ and $a_{2\tau}$.
Second, we show that the choice of $\tau$ in
Sec.~\ref{subsec:pae-gap-calibration} keeps the gap estimator stable.
Third, we specify how $a_\tau$ and $a_{2\tau}$ are estimated by
taking the median of independent PAE runs.
Fourth, we define $\widehat\Delta$ for every measurement outcome,
including the exceptional ones.
Fifth, we bound the error of $\widehat\Delta$ in terms of the errors
of the estimates of $a_\tau$ and $a_{2\tau}$
(Lemma~\ref{lem:gap-perturbation}) and combine this bound with the
statistical guarantee of the PAE estimates into the additive gap
guarantee (Corollary~\ref{cor:gap-additive}).
Finally, we bound the Hamiltonian-evolution time and depth of the
PAE runs (Lemma~\ref{lem:pae-resources}).

The gap estimator in Eq.~\eqref{eq:gap-estimator} uses estimates of
$a_\tau$ and $a_{2\tau}$, which we obtain by PAE~\cite{OshioPAE};
we first describe the oracle used in PAE.
PAE estimates a probability $a\in[0,1]$ from queries to a unitary
$U_a$, called the oracle, and its inverse $U_a^\dagger$, where $U_a$
acts on an $n$-qubit register and a flag qubit $f$ as
\begin{equation}
    U_a\ket{0^n}\ket{0}_f
    =\sqrt{1-a}\,\ket{\phi_0}\ket{0}_f
    +\sqrt{a}\,\ket{\phi_1}\ket{1}_f
    \label{eq:pae-oracle-form}
\end{equation}
with normalized $n$-qubit states $\ket{\phi_0}$ and $\ket{\phi_1}$.
For $s\in\{\tau,2\tau\}$, we define $U_{a_s}$ on the system register
and $f$ by
\begin{equation}
    \begin{aligned}
        U_{a_s}
        &:=F_0\left(U_\psi^\dagger e^{\mathrm{i}Hs}U_\psi
        \otimes I_f\right),\\
        F_0
        &:=\ket{0^n}\!\bra{0^n}\otimes X_f
        +\left(I-\ket{0^n}\!\bra{0^n}\right)\otimes I_f,
    \end{aligned}
    \label{eq:survival-oracle}
\end{equation}
where $X_f$ is the Pauli $X$ operator on $f$.
To show that $U_{a_s}$ satisfies Eq.~\eqref{eq:pae-oracle-form}
with $a=a_s$, we decompose
$U_\psi^\dagger e^{\mathrm{i}Hs}U_\psi\ket{0^n}
=U_\psi^\dagger e^{\mathrm{i}Hs}\ket{\psi}$ into its components
along and orthogonal to $\ket{0^n}$:
\begin{equation}
    U_\psi^\dagger e^{\mathrm{i}Hs}U_\psi\ket{0^n}
    =g(s)\ket{0^n}+\sqrt{1-a_s}\,\ket{\xi_s},
    \label{eq:survival-oracle-decomposition}
\end{equation}
where $\ket{\xi_s}$ is the normalized component orthogonal to
$\ket{0^n}$.
The first coefficient is
$\bra{0^n}U_\psi^\dagger e^{\mathrm{i}Hs}\ket{\psi}
=\bra{\psi}e^{\mathrm{i}Hs}\ket{\psi}=g(s)$, and the second follows
from normalization and $|g(s)|^2=a_s$.
Applying $F_0$ to Eq.~\eqref{eq:survival-oracle-decomposition}
tensored with $\ket{0}_f$ flips $f$ only in the first term, so that
\begin{equation}
    U_{a_s}\ket{0^n}\ket{0}_f
    =\sqrt{1-a_s}\,\ket{\xi_s}\ket{0}_f
    +g(s)\ket{0^n}\ket{1}_f,
\end{equation}
which is Eq.~\eqref{eq:pae-oracle-form} with $a=a_s$,
$\ket{\phi_0}=\ket{\xi_s}$, and
$\ket{\phi_1}=[g(s)/|g(s)|]\ket{0^n}$, since $|g(s)|=\sqrt{a_s}$.

As the second step, we show that the choice of $\tau$ in
Sec.~\ref{subsec:pae-gap-calibration} keeps the gap estimator stable.
With
\begin{equation}
    \tau=\frac{\pi}{\Delta_{\min}+\Delta_{\max}},
    \qquad \theta_{\rm p}:=\Delta_{\min}\tau,
    \label{eq:gap-fixed-time}
\end{equation}
the gap bounds in Eq.~\eqref{eq:prior-gap-bounds} give
$0<\theta_{\rm p}\leq\pi/2$ and
\begin{equation}
    \begin{aligned}
    &\theta_{\rm p}\leq\Delta\tau\leq\pi-\theta_{\rm p},\\
    &1-a_\tau\geq4q\sin^2(\theta_{\rm p}/2),
    \qquad \sin(\Delta\tau)\geq\sin\theta_{\rm p}>0,
    \end{aligned}
    \label{eq:gap-prior-window}
\end{equation}
so that, in Eq.~\eqref{eq:gap-cosine-relation}, the denominator
$1-a_\tau$ is bounded away from zero and $\cos(\Delta\tau)$ is bounded
away from $\pm1$.

As the third step, we define the estimates $\widehat a_\tau$ and
$\widehat a_{2\tau}$ of the survival probabilities using
PAE~\cite{OshioPAE}.
The guarantee of PAE is a bound on the root-mean-square error (RMSE)
of its output, whereas our analysis requires a bound on the additive
error $|\widehat a_s-a_s|$ that holds with a prescribed probability.
We convert the former into the latter by taking the median of
independent runs~\cite{Jerrum1986}.
Specifically, for a target accuracy $\varepsilon_a>0$ and a failure
probability $\delta_a\in(0,1)$, we run PAE with RMSE at most
$\varepsilon_a/2$ independently $r_a$ times for each
$s\in\{\tau,2\tau\}$ and let $\widehat a_s$ be the median of the
$r_a$ outputs, where $r_a$ is the smallest odd integer satisfying
\begin{equation}
    r_a\geq8\log\frac{2}{\delta_a}.
    \label{eq:pae-confidence-repetitions}
\end{equation}
Then $|\widehat a_s-a_s|\leq\varepsilon_a$ holds for both
$s\in\{\tau,2\tau\}$ with probability at least $1-\delta_a$.

As the fourth step, we define the gap estimator.
When $1-\widehat a_\tau>0$, let
\begin{equation}
    C_{\rm raw}:=
    \frac{1-\widehat a_{2\tau}}{2(1-\widehat a_\tau)}-1.
    \label{eq:gap-raw-ratio-revised}
\end{equation}
We define
\begin{equation}
    \widehat\Delta:=
    \begin{cases}
    \displaystyle\frac{1}{\tau}\arccos\!\left(
       \operatorname{clip}_{\mathcal C_\Delta}(C_{\rm raw})\right),
       &1-\widehat a_\tau>0,\\[1mm]
    (\Delta_{\min}+\Delta_{\max})/2,&\text{otherwise},
    \end{cases}
    \label{eq:gap-estimator-success-event-revised}
\end{equation}
where $\mathcal C_\Delta:=[-\cos\theta_{\rm p},\cos\theta_{\rm p}]$ is
the range of $\cos(\Delta\tau)$ allowed by
Eq.~\eqref{eq:gap-prior-window}, and
$\operatorname{clip}_{\mathcal C_\Delta}(x)$ denotes the point of
$\mathcal C_\Delta$ closest to $x$.
Note that this definition confines $\widehat\Delta$ to
$[\Delta_{\min},\Delta_{\max}]$ and hence bounds
$t_*=2\pi/\widehat\Delta$:
\begin{equation}
    \begin{aligned}
    &\widehat\Delta\in[\Delta_{\min},\Delta_{\max}],
    \qquad \theta_{\rm p}\leq\widehat\Delta\tau\leq\pi-\theta_{\rm p},\\
    &\frac{2\pi}{\Delta_{\max}}\leq t_*\leq\frac{2\pi}{\Delta_{\min}},
    \qquad \frac{t_*}{\tau}\leq\frac{2\pi}{\theta_{\rm p}}.
    \end{aligned}
    \label{eq:revival-calibration-time-ratio}
\end{equation}

As the fifth step, we bound the gap-estimation error
$|\widehat\Delta-\Delta|$ by the amplitude-estimation error
$\max_{s\in\{\tau,2\tau\}}|\widehat a_s-a_s|$ in the following lemma.

\begin{lemma}
\label{lem:gap-good-event-revised}
\label{lem:gap-perturbation}
Write
\begin{equation}
    e_1:=\widehat a_\tau-a_\tau,\qquad
    e_2:=\widehat a_{2\tau}-a_{2\tau},
    \label{eq:gap-errors-revised}
\end{equation}
and set
\begin{equation}
    \begin{aligned}
    \kappa_d&:=4\sin^2(\theta_{\rm p}/2),\qquad
    \gamma_f:=\frac{\kappa_d}{2},\\
    C_\Delta&:=\frac{5}{\kappa_d\sin\theta_{\rm p}}.
    \end{aligned}
    \label{eq:gap-fine-event-revised}
\end{equation}
If $\max(|e_1|,|e_2|)\leq\varepsilon_a\leq\gamma_f q$, then
$1-\widehat a_\tau>0$ and
\begin{equation}
    |\widehat\Delta-\Delta|
    \leq\frac{4|e_1|+|e_2|}{\kappa_d q\sin\theta_{\rm p}\,\tau}
    \leq\frac{C_\Delta\varepsilon_a}{q\tau}.
    \label{eq:gap-local-bound-revised}
\end{equation}
\end{lemma}

\begin{proof}
We first bound the observed denominator away from zero, then perturb
the cosine ratio, and finally transfer the resulting error through
the inverse cosine.
Put $d:=1-a_\tau$ and $n:=1-a_{2\tau}$. Equations
\eqref{eq:gap-prior-window} and \eqref{eq:gap-cosine-relation}
give $d\geq\kappa_d q$ and
$0\leq n/d=2[1+\cos(\Delta\tau)]\leq4$.
Since $|e_1|\leq\kappa_d q/2\leq d/2$, the observed denominator
satisfies $d-e_1\geq d/2>0$. Direct subtraction yields
\begin{equation}
    \begin{aligned}
    |C_{\rm raw}-\cos(\Delta\tau)|
    &=\left|\frac{(n/d)e_1-e_2}{2(d-e_1)}\right|\\
    &\leq\frac{4|e_1|+|e_2|}{d}
    \leq\frac{4|e_1|+|e_2|}{\kappa_d q}.
    \end{aligned}
    \label{eq:gap-ratio-perturbation-revised}
\end{equation}
The true cosine belongs to $\mathcal C_\Delta$, so clipping
$C_{\rm raw}$ to this interval cannot increase its distance
from the true cosine.
On $\mathcal C_\Delta$, the derivative of $\arccos$ has magnitude
at most $1/\sin\theta_{\rm p}$. Applying the mean-value theorem and
using $\arccos(\cos(\Delta\tau))=\Delta\tau$ proves
Eq.~\eqref{eq:gap-local-bound-revised}.
\end{proof}

By combining Lemma~\ref{lem:gap-perturbation} with the probability
guarantee for $\widehat a_\tau$ and $\widehat a_{2\tau}$ stated
immediately after Eq.~\eqref{eq:pae-confidence-repetitions}, the
following corollary gives the bound on $|\widehat\Delta-\Delta|$ in
Eq.~\eqref{eq:gap-additive-scaling}.

\begin{corollary}
\label{cor:gap-additive}
Define
\begin{equation}
    \mathcal G_a:=
    \left\{\max_{s\in\{\tau,2\tau\}}
                    |\widehat a_s-a_s|\leq\varepsilon_a\right\}.
    \label{eq:amplitude-success-event}
\end{equation}
The PAE estimates above satisfy
\begin{equation}
    \Pr(\mathcal G_a^c)\leq\delta_a.
    \label{eq:gap-fine-failure-revised}
\end{equation}
If $\varepsilon_a\leq\gamma_f q_{\min}$, then on $\mathcal G_a$,
\begin{equation}
    |\widehat\Delta-\Delta|
    \leq\frac{C_\Delta\varepsilon_a}{q\tau}
    =O\!\left(\frac{\Delta\varepsilon_a}{q}\right).
    \label{eq:gap-success-additive}
\end{equation}
\end{corollary}

\begin{proof}
Taking the median of $r_a$ independent PAE runs as in
Eq.~\eqref{eq:pae-confidence-repetitions}, together with a union
bound for the two probabilities, gives
$\Pr(\mathcal G_a^c)\leq2e^{-r_a/8}\leq\delta_a$.
On $\mathcal G_a$, apply Lemma~\ref{lem:gap-perturbation} and
use $\tau=\Theta(\Delta^{-1})$.
\end{proof}

Finally, we bound the Hamiltonian-evolution time and depth of the
PAE runs used above in the following lemma.

\begin{lemma}
\label{lem:pae-resources}
For degree of parallelization $P\geq2$, the PAE runs used above require
total Hamiltonian-evolution time $T_H^{\rm PAE}$ and depth
$D_H^{\rm PAE}$ satisfying
\begin{equation}
    \begin{aligned}
        T_H^{\rm PAE}
        &=\mathcal O\!\left(
            \frac{\varepsilon_a^{-1}+P\log P}{\Delta}
            \log\frac{2}{\delta_a}
        \right),\\
        D_H^{\rm PAE}
        &=\mathcal O\!\left(
            \frac{(P\varepsilon_a)^{-1}+\log P}{\Delta}
        \right).
    \end{aligned}
    \label{eq:appC-pae-evolution-resources}
\end{equation}
\end{lemma}

\begin{proof}
We quantify the oracle resources required by the PAE calls used above.
For parallel width $P\geq2$ and single-run RMSE
$\sigma_a=\varepsilon_a/2$, the guarantee of
Ref.~\cite{OshioPAE} bounds the total number of amplitude-oracle
queries and the oracle depth as
\begin{equation}
    \begin{aligned}
        N_{\rm A}
        &=\mathcal O\!\left(\varepsilon_a^{-1}+P\log P\right),\\
        D_{\rm A}^{\rm orc}
        &=\mathcal O\!\left((P\varepsilon_a)^{-1}+\log P\right).
    \end{aligned}
    \label{eq:appC-pae-oracle-resources}
\end{equation}
We convert these oracle resources into the Hamiltonian-evolution
cost of gap estimation.
By the construction of the oracle in Eq.~\eqref{eq:survival-oracle},
each amplitude-oracle query uses a constant number of evolutions of
duration at most $2\tau$.
Accounting for the two survival probabilities and the
$r_a=\mathcal O(\log(2/\delta_a))$ median repetitions in
Eq.~\eqref{eq:pae-confidence-repetitions} gives
Eq.~\eqref{eq:appC-pae-evolution-resources}.
Here we used $\tau=\Theta(\Delta^{-1})$ at fixed
$\Delta_{\max}/\Delta_{\min}$.
\end{proof}

\section{Signal near the estimated decay-free time}
\label{app:estimated-revival}

In this appendix, we prove Eq.~\eqref{eq:decay-and-bias-main} in
Sec.~\ref{subsec:estimated-revival} by bounding the effective-energy
bias $|E_{\rm eff}-E_0|$ and the signal magnitude $|g(t_*)|^P$ at the
estimated decay-free time $t_*=2\pi/\widehat\Delta$.
We also show that setting the target accuracy of the amplitude
estimation to $\varepsilon_a=\Theta(P^{-1})$ ensures
$|g(t_*)|^{P}\geq e^{-1/4}$, which supplies the
visibility lower bound used in the RPE analysis of
Appendix~\ref{app:attenuated-rpe}.

For clarity, we prove Eq.~\eqref{eq:decay-and-bias-main} in two
steps.
First, we bound $|E_{\rm eff}-E_0|$ in terms of
$|\widehat\Delta-\Delta|$
(Lemma~\ref{lem:nonasymptotic-phase-bias}).
Second, we set $\varepsilon_a=\Theta(P^{-1})$ in the bound on
$|\widehat\Delta-\Delta|$ of Eq.~\eqref{eq:gap-success-additive},
which holds when $|\widehat a_s-a_s|\leq\varepsilon_a$ for
$s\in\{\tau,2\tau\}$, and substitute it into this bound and into
Eq.~\eqref{eq:revival-factor-modulus-exact} to obtain
Eq.~\eqref{eq:decay-and-bias-main}.

To simplify the analysis below, we first express the magnitude and
the phase of $g(t_*)$ in terms of the gap-estimation error
$\widehat\Delta-\Delta$.
Define
\begin{equation}
    \varepsilon_\Delta:=\widehat\Delta-\Delta,
    \qquad x:=\varepsilon_\Delta\,t_*.
    \label{eq:revival-error-x}
\end{equation}
Because $\Delta t_*=2\pi-x$, Eq.~\eqref{eq:two-level-signal} becomes
\begin{equation}
    g(t_*)=e^{\mathrm{i}E_0t_*}
    \left(c_0+c_ie^{-\mathrm{i}x}\right).
    \label{eq:estimated-revival-signal}
\end{equation}
Hence the squared magnitude of $g(t_*)$ is
\begin{equation}
    |c_0+c_ie^{-\mathrm{i}x}|^2
    =1-4q\sin^2\!\left(\frac{x}{2}\right),
    \label{eq:revival-factor-modulus-exact}
\end{equation}
and, by Eq.~\eqref{eq:effective-energy-main}, its phase gives
$E_{\rm eff}-E_0=\arg(c_0+c_ie^{-\mathrm{i}x})/t_*$.

As the first of the two steps described above, the following lemma
bounds $|E_{\rm eff}-E_0|$ in terms of $|\widehat\Delta-\Delta|$.
\begin{lemma}
\label{lem:nonasymptotic-phase-bias}
If $qx^2\leq1/4$, the continuous argument
\begin{equation}
    \vartheta(x):=\arg(c_0+c_ie^{-\mathrm{i}x}),
    \qquad \vartheta(0)=0,
    \label{eq:vartheta-definition}
\end{equation}
is well defined and the effective energy
\begin{equation}
    E_{\rm eff}:=E_0+\frac{\vartheta(x)}{t_*}
    \label{eq:effective-energy-definition}
\end{equation}
satisfies
\begin{equation}
    |E_{\rm eff}-E_0|
    \leq2c_i|\widehat\Delta-\Delta|.
    \label{eq:phase-bias-pointwise}
\end{equation}
Moreover,
$e^{\mathrm{i}t_*E_{\rm eff}}=g(t_*)/|g(t_*)|$.
\end{lemma}

\begin{proof}
Every $u$ between zero and $x$ obeys $qu^2\leq qx^2\leq1/4$.
Equation~\eqref{eq:revival-factor-modulus-exact} and
$4\sin^2(u/2)\leq u^2$ give
\begin{equation}
    |c_0+c_ie^{-\mathrm{i}u}|^2
    \geq1-qu^2\geq\frac{3}{4}>\frac{1}{2}.
    \label{eq:phase-factor-away-from-zero}
\end{equation}
Thus the factor does not cross the origin along the path from zero to $x$.
The derivative of its continuous argument satisfies
\begin{equation}
    |\vartheta'(u)|
    \leq\frac{c_i}{|c_0+c_ie^{-\mathrm{i}u}|}
    \leq\sqrt{2}c_i\leq2c_i.
    \label{eq:phase-derivative-bound}
\end{equation}
Integration from zero to $x$, followed by division by $t_*$, proves
Eq.~\eqref{eq:phase-bias-pointwise}.
The final identity follows directly from
Eq.~\eqref{eq:estimated-revival-signal} and the definition of
$E_{\rm eff}$.
\end{proof}

As the second of the two steps described above, we substitute the
bound on $|\widehat\Delta-\Delta|$ in
Eq.~\eqref{eq:gap-success-additive} into the bound of
Lemma~\ref{lem:nonasymptotic-phase-bias} and then into
Eq.~\eqref{eq:revival-factor-modulus-exact} to obtain
Eq.~\eqref{eq:decay-and-bias-main}.
We set the target accuracy of the amplitude estimation to
$\varepsilon_a=\kappa_a/P$ with a fixed constant $\kappa_a>0$ and
assume that
\begin{equation}
    P\geq\max\!\left\{
        \frac{\kappa_a}{\gamma_f q_{\min}},\,
        \frac{4\pi C_\Delta\kappa_a}{\theta_{\rm p}\sqrt{q_{\min}}}
    \right\}.
    \label{eq:appD-P-threshold-bias}
\end{equation}
The first condition gives $\varepsilon_a\leq\gamma_f q_{\min}$, so
that Corollary~\ref{cor:gap-additive} gives
$|\widehat\Delta-\Delta|\leq C_\Delta\kappa_a/(qP\tau)$ on the event
$\mathcal G_a$ of Eq.~\eqref{eq:amplitude-success-event}, which has
probability at least $1-\delta_a$.
Together with $t_*/\tau\leq2\pi/\theta_{\rm p}$
[Eq.~\eqref{eq:revival-calibration-time-ratio}] and
$q\geq q_{\min}$, the second condition then gives $qx^2\leq1/4$, so
that Lemma~\ref{lem:nonasymptotic-phase-bias} applies.
Using $c_i/q=1/c_0$ and $\tau=\Theta(\Delta^{-1})$, we obtain, on
$\mathcal G_a$,
\begin{equation}
    \begin{aligned}
        |\widehat\Delta-\Delta|
        &\leq\frac{C_\Delta\kappa_a}{qP\tau}
        =\mathcal O\!\left(\frac{\Delta}{qP}\right),\\
        |E_{\rm eff}-E_0|
        &\leq\frac{2C_\Delta\kappa_a}{c_0P\tau}
        =\mathcal O\!\left(\frac{\Delta}{c_0P}\right).
    \end{aligned}
    \label{eq:appD-calibrated-bias}
\end{equation}

We next substitute the bound on $|\widehat\Delta-\Delta|$ in
Eq.~\eqref{eq:appD-calibrated-bias} into
Eq.~\eqref{eq:revival-factor-modulus-exact} to show that the
magnitude $|g(t_*)|^P$, which we call the visibility, is bounded
below by a constant.
As above, we work on $\mathcal G_a$ and assume
Eq.~\eqref{eq:appD-P-threshold-bias}, so that
Eq.~\eqref{eq:appD-calibrated-bias} and $qx^2\leq1/4$ hold.
Equations~\eqref{eq:estimated-revival-signal}
and~\eqref{eq:revival-factor-modulus-exact} give
\begin{equation}
    |g(t_*)|^P
    =\left[1-4q\sin^2(x/2)\right]^{P/2}.
    \label{eq:appD-stage-visibility}
\end{equation}
Using $4\sin^2(x/2)\leq x^2$ and $1-y\geq e^{-2y}$ for
$0\leq y\leq1/2$ with $y=qx^2$, we obtain
\begin{equation}
    |g(t_*)|^P\geq(1-qx^2)^{P/2}\geq e^{-qPx^2}.
    \label{eq:appD-visibility-lower-bound}
\end{equation}
The first line of Eq.~\eqref{eq:appD-calibrated-bias} gives
\begin{equation}
    qPx^2
    \leq\frac{C_\Delta^2\kappa_a^2}{qP}
        \left(\frac{t_*}{\tau}\right)^2
    =\mathcal O\!\left(\frac{1}{qP}\right).
    \label{eq:appD-visibility-exponent}
\end{equation}
Since $e^{-y}\geq1-y$,
Eqs.~\eqref{eq:appD-visibility-lower-bound}
and~\eqref{eq:appD-visibility-exponent} give
$|g(t_*)|^P\geq1-qPx^2=1-\mathcal O((qP)^{-1})$, which is the first
line of Eq.~\eqref{eq:decay-and-bias-main}.
Equation~\eqref{eq:phase-bias-pointwise},
$|E_{\rm eff}-E_0|\leq2c_i|\varepsilon_\Delta|$, gives the second line
of Eq.~\eqref{eq:decay-and-bias-main}, which completes its proof.

Finally, we show the bound $|g(t_*)|^P\geq e^{-1/4}$ stated at the
beginning of this appendix.
Using $t_*/\tau\leq2\pi/\theta_{\rm p}$
[Eq.~\eqref{eq:revival-calibration-time-ratio}] and $q\geq q_{\min}$
in Eq.~\eqref{eq:appD-visibility-exponent}, we find that
$qPx^2\leq1/4$, and hence $|g(t_*)|^P\geq e^{-1/4}$, whenever
\begin{equation}
    P\geq\frac{16\pi^2C_\Delta^2\kappa_a^2}
    {\theta_{\rm p}^2q_{\min}}.
    \label{eq:appD-P-threshold-vis}
\end{equation}

\section{Robust phase estimation with attenuated visibility}
\label{app:attenuated-rpe}

In this appendix, we evaluate the error $|\widehat E_0-E_0|$ and the
cost of the estimation of $E_0$ by RPE in
Sec.~\ref{subsec:estimated-revival}, which are used for
Eqs.~\eqref{eq:main-additive-bound}
and~\eqref{eq:main-resource-bound} of
Theorem~\ref{thm:main-ground-energy}, respectively.
We proceed in three steps.
First, we describe the concrete procedure by which RPE estimates the
phase $\phi_*$ of $g(t_*)$ at $t_*=2\pi/\widehat\Delta$, and show how
many circuit executions the procedure needs to estimate $\phi_*$ with
error $\mathcal O(P^{-1})$ (Lemma~\ref{lem:rpe-additive}).
Second, we bound $|\widehat E_0-E_0|$ when the known interval $I_0$ is
used to resolve the phase ambiguity modulo $2\pi$
(Lemma~\ref{lem:stable-phase-lift}).
Third, we evaluate the total Hamiltonian-evolution time
$T_H^{\rm RPE}$ and the depth $D_H^{\rm RPE}$ that RPE requires.
Throughout this appendix, we fix the gap estimate $\widehat\Delta$
obtained in Sec.~\ref{subsec:pae-gap-calibration}, and hence $t_*$:
all probabilities and expectation values below are those of the RPE
measurement outcomes for the fixed $\widehat\Delta$, and we write the
probabilities as $\Pr(\,\cdot\mid\widehat\Delta)$.

As the first of the three steps, we describe the procedure of
RPE~\cite{Belliardo2020,OshioPAE}, which estimates the phase $\phi_*$
of $g(t_*)$ in $K$ stages.
In stage $k\in\{1,\ldots,K\}$, RPE computes an estimate
$\widehat\phi_k$ of $\phi_*$ using the degree of parallelization
$P_k=2^{k-1}$, with $P_K=P$, and its output is the estimate of the
last stage, $\widehat\phi_*:=\widehat\phi_K$.
The measurement at $P_k$ determines $\phi_*$ only modulo $2\pi/P_k$,
and the estimate $\widehat\phi_{k-1}$ of the previous stage is used to
resolve this ambiguity.
We define this procedure concretely as follows.
In stage $k$, we execute the circuit of Fig.~\ref{fig:circuit-ghz}
with evolution time $t_*$ and degree of parallelization $P_k$
independently $\nu_k$ times in each of the two readout settings; the
numbers $\nu_k$ are specified in Lemma~\ref{lem:rpe-additive}.
Let $\overline X_k$ and $\overline Y_k$ be the averages of the
$\nu_k$ parity outcomes $X_{P_k}$ and $Y_{P_k}$, respectively.
Because Eq.~\eqref{eq:parallel-expectation} gives
$\mathbb E[\overline X_k+\mathrm i\overline Y_k]=g(t_*)^{P_k}$, whose
phase is $P_k\phi_*$, we estimate $P_k\phi_*$ modulo $2\pi$ by
\begin{equation}
    \widehat\theta_k:=
    \arg\!\left(\overline X_k+\mathrm i\overline Y_k\right)
    \in(-\pi,\pi].
    \label{eq:rpe-stage-angle}
\end{equation}
The values of $\phi_*$ compatible with $\widehat\theta_k$ are
$(\widehat\theta_k+2\pi m)/P_k$ with $m\in\mathbb Z$.
We set $\widehat\phi_1:=\widehat\theta_1$ and, for $k\geq2$, choose
among these values the one closest to $\widehat\phi_{k-1}$,
\begin{equation}
    \widehat\phi_k\in
    \left\{\frac{\widehat\theta_k+2\pi m}{P_k}:m\in\mathbb Z\right\}
    \quad\text{closest to }\widehat\phi_{k-1}.
    \label{eq:rpe-nearest-lift}
\end{equation}

Because the equations above leave $\widehat\phi_k$ undetermined for
two exceptional kinds of measurement outcomes, we define
$\widehat\phi_k$ for these outcomes separately.
If $\overline X_k=\overline Y_k=0$, for which
Eq.~\eqref{eq:rpe-stage-angle} is undefined, we set
$\widehat\theta_k:=0$.
If two values in Eq.~\eqref{eq:rpe-nearest-lift} are equally close to
$\widehat\phi_{k-1}$, we choose the smaller one.

The following lemma gives the number
$\nu_k$ of circuit executions with which RPE estimates $\phi_*$ with
error $\mathcal O(P^{-1})$, and the total number of controlled
evolutions $e^{\mathrm iHt_*}$ that RPE then uses.

\begin{lemma}
\label{lem:rpe-additive}
Suppose that $|g(t_*)|^{P}\geq V_{\min}$ for a constant $V_{\min}>0$.
Fix $\alpha\in(0,\pi/3)$ and $\delta_R\in(0,1)$, and set
$h:=V_{\min}\sin\alpha/(2\sqrt2)$.
Let the number $\nu_k$ of circuit executions in each readout setting
at stage $k$ be
\begin{equation}
    \begin{aligned}
        \nu_k&=\left\lceil
            A(K-k+1)+B\log\frac{1}{\delta_R}
        \right\rceil,\\
        A&\geq\frac{\log5}{2h^2},
        \qquad B\geq\frac{1}{2h^2},
    \end{aligned}
    \label{eq:rpe-shot-allocation}
\end{equation}
where $A$ and $B$ are constants, and let
\begin{equation}
    d_{\Torus}(u,v):=\min_{m\in\mathbb Z}|u-v+2\pi m|
    \label{eq:circular-distance}
\end{equation}
denote the circular distance between two phases $u$ and $v$.
Then the output $\widehat\phi_*$ of RPE satisfies
\begin{equation}
    \Pr\!\left(
        d_{\Torus}(\widehat\phi_*,\phi_*)>\frac{\alpha}{P}
        \,\middle|\,\widehat\Delta
    \right)\leq\delta_R,
    \label{eq:attenuated-rpe-final-bound}
\end{equation}
and the total number of controlled evolutions
$e^{\mathrm iHt_*}$ over all stages and both readout settings
satisfies
\begin{equation}
    2\sum_{k=1}^{K}P_k\nu_k
    \leq4\left(2A+B\log\frac{1}{\delta_R}+1\right)P
    =\mathcal O\!\left(P\log\frac{2}{\delta_R}\right).
    \label{eq:rpe-resource-sums}
\end{equation}
\end{lemma}

\begin{proof}
We prove Eq.~\eqref{eq:attenuated-rpe-final-bound} in three parts and
then prove Eq.~\eqref{eq:rpe-resource-sums}.
In the first part, we show that, for each $k$,
$d_{\Torus}(\widehat\theta_k,P_k\phi_*)<\alpha$ holds except with
probability at most $4e^{-2\nu_kh^2}$.
In the second part, we show that
$d_{\Torus}(\widehat\phi_*,\phi_*)<\alpha/P$ holds if
$d_{\Torus}(\widehat\theta_k,P_k\phi_*)<\alpha$ holds for all $k$.
In the third part, we show that the probabilities $4e^{-2\nu_kh^2}$
sum to at most $\delta_R$, which gives
Eq.~\eqref{eq:attenuated-rpe-final-bound} by a union bound over $k$.

Before the first part, we introduce the notation used in the
proof.
We write $\overline Z_k:=\overline X_k+\mathrm i\overline Y_k$, so
that $\widehat\theta_k$ is the phase of $\overline Z_k$ and
$P_k\phi_*$ is the phase of $g(t_*)^{P_k}$.

In the first part, we bound, for each $k\in\{1,\ldots,K\}$, the
probability that $d_{\Torus}(\widehat\theta_k,P_k\phi_*)\geq\alpha$.
We first use Hoeffding's inequality to bound the probability that the
real or imaginary part of $\overline Z_k-g(t_*)^{P_k}$ is at least
$2h$ in absolute value, and then show that
$d_{\Torus}(\widehat\theta_k,P_k\phi_*)<\alpha$ holds otherwise.
The averages $\overline X_k$ and $\overline Y_k$ are each taken over
$\nu_k$ independent outcomes with values in $\{-1,+1\}$, and their
expectation values are $\operatorname{Re}[g(t_*)^{P_k}]$ and
$\operatorname{Im}[g(t_*)^{P_k}]$ by
Eqs.~\eqref{eq:x-output-distribution}
and~\eqref{eq:y-output-distribution}.
Hoeffding's inequality and a union bound over the two readout
settings therefore give
\begin{equation}
    \begin{aligned}
        &\Pr\!\Bigl(
            \bigl|\operatorname{Re}\bigl(
                \overline Z_k-g(t_*)^{P_k}\bigr)\bigr|\geq2h\\
        &\qquad\ \text{or}\
            \bigl|\operatorname{Im}\bigl(
                \overline Z_k-g(t_*)^{P_k}\bigr)\bigr|\geq2h
            \,\Bigm|\,\widehat\Delta
        \Bigr)\\
        &\leq4e^{-2\nu_kh^2}.
    \end{aligned}
    \label{eq:rpe-hoeffding}
\end{equation}
We next consider the complement of the event in
Eq.~\eqref{eq:rpe-hoeffding}, in which
$|\operatorname{Re}(\overline Z_k-g(t_*)^{P_k})|<2h$ and
$|\operatorname{Im}(\overline Z_k-g(t_*)^{P_k})|<2h$, and show that
the two inequalities imply
$d_{\Torus}(\widehat\theta_k,P_k\phi_*)<\alpha$.
Because $|g(t_*)|\leq1$ and $P_k\leq P$, the assumption of the lemma
gives $|g(t_*)|^{P_k}\geq|g(t_*)|^{P}\geq V_{\min}$, and hence
\begin{equation}
    \bigl|\overline Z_k-g(t_*)^{P_k}\bigr|<2\sqrt2\,h
    =V_{\min}\sin\alpha\leq|g(t_*)|^{P_k}\sin\alpha.
    \label{eq:rpe-vector-distance}
\end{equation}
Then $|\overline Z_k/g(t_*)^{P_k}-1|<\sin\alpha<1$, so that
$\overline Z_k\neq0$ and the phase of $\overline Z_k/g(t_*)^{P_k}$
has an absolute value of at most
$\arcsin|\overline Z_k/g(t_*)^{P_k}-1|<\alpha$.
Because the phase of $\overline Z_k/g(t_*)^{P_k}$ equals
$\widehat\theta_k-P_k\phi_*$ modulo $2\pi$, we obtain
$d_{\Torus}(\widehat\theta_k,P_k\phi_*)<\alpha$.
Hence $d_{\Torus}(\widehat\theta_k,P_k\phi_*)\geq\alpha$ implies
$|\operatorname{Re}(\overline Z_k-g(t_*)^{P_k})|\geq2h$ or
$|\operatorname{Im}(\overline Z_k-g(t_*)^{P_k})|\geq2h$, and
Eq.~\eqref{eq:rpe-hoeffding} gives
\begin{equation}
    \Pr\!\left(
        d_{\Torus}(\widehat\theta_k,P_k\phi_*)\geq\alpha
        \,\middle|\,\widehat\Delta
    \right)\leq4e^{-2\nu_kh^2}.
    \label{eq:rpe-stage-failure}
\end{equation}

We prove the second part by induction on $k$.
Suppose that
\begin{equation}
    d_{\Torus}(\widehat\theta_k,P_k\phi_*)<\alpha
    \qquad\text{for all }k\in\{1,\ldots,K\}.
    \label{eq:rpe-stage-condition}
\end{equation}
The statement proved by induction is that there is $\phi\in\mathbb R$
with $\phi-\phi_*\in2\pi\mathbb Z$ such that
\begin{equation}
    |\widehat\phi_k-\phi|<\frac{\alpha}{P_k}
    \qquad\text{for all }k\in\{1,\ldots,K\}.
    \label{eq:rpe-induction-claim}
\end{equation}
Because $\widehat\phi_*=\widehat\phi_K$ and $P_K=P$,
Eq.~\eqref{eq:rpe-induction-claim} with $k=K$ gives
$d_{\Torus}(\widehat\phi_*,\phi_*)\leq|\widehat\phi_K-\phi|<\alpha/P$.
In the base case $k=1$, because $\widehat\phi_1=\widehat\theta_1$ and
$P_1=1$, Eq.~\eqref{eq:rpe-stage-condition} provides an integer $m_1$
such that $\phi:=\phi_*+2\pi m_1$ satisfies
$|\widehat\phi_1-\phi|<\alpha$.
In the induction step, let $k\geq2$ and suppose that
$|\widehat\phi_{k-1}-\phi|<\alpha/P_{k-1}$.
Because $P_k$ is an integer, $P_k\phi-P_k\phi_*\in2\pi\mathbb Z$, so
Eq.~\eqref{eq:rpe-stage-condition} provides an integer $m_k$ such that
$|\widehat\theta_k+2\pi m_k-P_k\phi|<\alpha$.
Dividing by $P_k$, we find that the value
$\phi_k^\circ:=(\widehat\theta_k+2\pi m_k)/P_k$ in
Eq.~\eqref{eq:rpe-nearest-lift} satisfies
$|\phi_k^\circ-\phi|<\alpha/P_k$.
Since $P_{k-1}=P_k/2$ and $\alpha<\pi/3$,
\begin{equation}
    \begin{aligned}
        |\phi_k^\circ-\widehat\phi_{k-1}|
        &\leq|\phi_k^\circ-\phi|+|\phi-\widehat\phi_{k-1}|\\
        &<\frac{\alpha}{P_k}+\frac{\alpha}{P_{k-1}}
        =\frac{3\alpha}{P_k}<\frac{\pi}{P_k}.
    \end{aligned}
    \label{eq:rpe-near-candidate}
\end{equation}
The values in Eq.~\eqref{eq:rpe-nearest-lift} are spaced by
$2\pi/P_k$, so every value other than $\phi_k^\circ$ is farther than
$\pi/P_k$ from $\widehat\phi_{k-1}$.
Hence $\phi_k^\circ$ is the unique value closest to
$\widehat\phi_{k-1}$, so that $\widehat\phi_k=\phi_k^\circ$ and
$|\widehat\phi_k-\phi|<\alpha/P_k$.

For the third part, the second part shows that
$d_{\Torus}(\widehat\phi_*,\phi_*)>\alpha/P$ implies
$d_{\Torus}(\widehat\theta_k,P_k\phi_*)\geq\alpha$ for at least one
$k$.
Equation~\eqref{eq:rpe-shot-allocation} gives
$2\nu_kh^2\geq(K-k+1)\log5+\log(1/\delta_R)$, that is,
$e^{-2\nu_kh^2}\leq\delta_R5^{-(K-k+1)}$.
Equation~\eqref{eq:rpe-stage-failure} and a union bound over $k$
therefore give
\begin{equation}
    \begin{aligned}
        \Pr\!\left(
            d_{\Torus}(\widehat\phi_*,\phi_*)>\frac{\alpha}{P}
            \,\middle|\,\widehat\Delta
        \right)
        &\leq4\sum_{k=1}^{K}e^{-2\nu_kh^2}\\
        &\leq4\delta_R\sum_{j=1}^{K}5^{-j}<\delta_R,
    \end{aligned}
    \label{eq:rpe-geometric-error-sum}
\end{equation}
which proves Eq.~\eqref{eq:attenuated-rpe-final-bound}.

It remains to prove Eq.~\eqref{eq:rpe-resource-sums}.
Equation~\eqref{eq:rpe-shot-allocation} gives
$\nu_k\leq A(K-k+1)+B\log(1/\delta_R)+1$.
Because $P_k=2^{-(K-k)}P$,
\begin{equation}
    \begin{aligned}
        \sum_{k=1}^{K}P_k(K-k+1)
        &=P\sum_{j=0}^{K-1}\frac{j+1}{2^j}<4P,\\
        \sum_{k=1}^{K}P_k&=2P-1<2P.
    \end{aligned}
    \label{eq:rpe-weighted-sum}
\end{equation}
Hence
$2\sum_{k=1}^{K}P_k\nu_k<4[2A+B\log(1/\delta_R)+1]P$, which is the
inequality in Eq.~\eqref{eq:rpe-resource-sums}.
The right-hand side is $\mathcal O(P\log(2/\delta_R))$ because $A$
and $B$ are constants and $\log(2/\delta_R)>\log2$.
\end{proof}

As the second of the three steps, the following lemma bounds
$|\widehat E_0-E_0|$ for the estimator in
Eq.~\eqref{eq:ground-energy-estimator}, which resolves the phase
ambiguity modulo $2\pi$ using the known interval $I_0$.
\begin{lemma}
\label{lem:stable-phase-lift}
If $t_*|I_0|\leq\pi$, the estimate $\widehat E_0$ in
Eq.~\eqref{eq:ground-energy-estimator} satisfies
\begin{equation}
    |\widehat E_0-E_0|
    \leq\frac{2}{t_*}d_{\Torus}(\widehat\phi_*,t_*E_0).
    \label{eq:stable-phase-lift-bound}
\end{equation}
\end{lemma}
\begin{proof}
Since $E_0\in I_0$ and $\widehat E_0$ minimizes
$d_{\Torus}(t_*u,\widehat\phi_*)$ over $u\in I_0$ in
Eq.~\eqref{eq:ground-energy-estimator}, we have
$d_{\Torus}(t_*\widehat E_0,\widehat\phi_*)
\leq d_{\Torus}(t_*E_0,\widehat\phi_*)$.
Together with the circular triangle inequality, this gives
\[
    d_{\Torus}(t_*\widehat E_0,t_*E_0)
    \leq d_{\Torus}(t_*\widehat E_0,\widehat\phi_*)
       +d_{\Torus}(\widehat\phi_*,t_*E_0)
    \leq2d_{\Torus}(\widehat\phi_*,t_*E_0).
\]
Since $\widehat E_0,E_0\in I_0$ and $t_*|I_0|\leq\pi$, the
left-hand side equals $t_*|\widehat E_0-E_0|$.
\end{proof}

We now bound the energy-estimation error $|\widehat E_0-E_0|$.
To use the bounds in Eq.~\eqref{eq:appD-calibrated-bias}, as in Appendix~\ref{app:estimated-revival}, we set $\varepsilon_a=\kappa_a/P$ and evaluate $|\widehat E_0-E_0|$ on the success event $\mathcal G_a$ defined in Eq.~\eqref{eq:amplitude-success-event}, assuming that $P$ satisfies Eq.~\eqref{eq:appD-P-threshold-bias}.
If we further take $P\geq2C_\Delta\kappa_a/(\theta_{\rm p}q_{\min})$, the assumption $t_*|I_0|\leq\pi$ of Lemma~\ref{lem:stable-phase-lift} holds on $\mathcal G_a$: specifically, Eq.~\eqref{eq:appD-calibrated-bias}, $q\geq q_{\min}$, and $\Delta\tau\geq\theta_{\rm p}$ [Eq.~\eqref{eq:gap-prior-window}] give $|\widehat\Delta-\Delta|\leq C_\Delta\kappa_a/(qP\tau)\leq\theta_{\rm p}/(2\tau)\leq\Delta/2$, so that $t_*=2\pi/\widehat\Delta\leq4\pi/\Delta$ and hence $t_*|I_0|\leq\pi$ by $|I_0|\leq\Delta/4$.
Whenever the RPE output satisfies $d_{\Torus}(\widehat\phi_*,\phi_*)\leq\alpha/P$, combining Lemma~\ref{lem:stable-phase-lift} with $|E_{\rm eff}-E_0|\leq2C_\Delta\kappa_a/(c_0P\tau)$ from Eq.~\eqref{eq:appD-calibrated-bias} yields
\begin{equation}
    \begin{aligned}
        |\widehat E_0-E_0|
        &\leq\frac{2}{t_*}
            d_{\Torus}(\widehat\phi_*,t_*E_0)\\
        &\leq\frac{2}{t_*}
            d_{\Torus}(\widehat\phi_*,\phi_*)
            +2|E_{\rm eff}-E_0|\\
        &\leq\frac{2\alpha}{Pt_*}
            +\frac{4C_\Delta\kappa_a}{c_0P\tau}\\
        &=\mathcal O\!\left(\frac{\Delta}{c_0P}\right),
    \end{aligned}
    \label{eq:appE-lifted-energy-error}
\end{equation}
where the second line uses the circular triangle inequality and $\phi_*\equiv t_*E_{\rm eff}\pmod{2\pi}$, and the last line uses $\tau,t_*=\Theta(\Delta^{-1})$ and $c_0\leq1$.

To establish the high-probability guarantee for this energy estimate, we specify the parameters of Lemma~\ref{lem:rpe-additive}.
For $P$ satisfying Eq.~\eqref{eq:appD-P-threshold-vis}, Appendix~\ref{app:estimated-revival} ensures $|g(t_*)|^P \geq e^{-1/4}$ on the event $\mathcal{G}_a$, allowing us to set $V_{\min}=e^{-1/4}$ and fix $\alpha \in (0,\pi/3)$ (e.g., $\alpha=\pi/4$).
Lemma~\ref{lem:rpe-additive} and Eq.~\eqref{eq:appE-lifted-energy-error} then guarantee that, for every $\widehat\Delta$ obtained on $\mathcal{G}_a$, there exists a constant $C_E > 0$ such that
\begin{equation}
    \Pr\!\left(
        |\widehat E_0-E_0|\leq\frac{C_E\Delta}{c_0P}
        \,\middle|\,\widehat\Delta
    \right)\geq 1-\delta_R.
    \label{eq:appE-conditional-energy-guarantee}
\end{equation}

As the third of the three steps, we evaluate the total Hamiltonian-evolution time $T_H^{\rm RPE}$ and the depth $D_H^{\rm RPE}$ of RPE, which enter Eq.~\eqref{eq:main-resource-bound}.
With $V_{\min}$ and $\alpha$ fixed as above, the coefficients $A$ and $B$ in Eq.~\eqref{eq:rpe-shot-allocation} are constants.
Since each circuit execution at stage $k$ applies $P_k$ evolutions of duration $t_*$ in parallel, combining Eq.~\eqref{eq:rpe-resource-sums} with $t_* = \Theta(\Delta^{-1})$ [Eq.~\eqref{eq:revival-calibration-time-ratio}] yields
\begin{equation}
    \begin{aligned}
        T_H^{\rm RPE}
        &=2t_*\sum_{k=1}^{K}P_k\nu_k
        \leq4t_*\left(2A+B\log\frac{1}{\delta_R}+1\right)P\\
        &=\mathcal O\!\left(
            \frac{P}{\Delta}\log\frac{2}{\delta_R}
        \right),\\
        D_H^{\rm RPE}&=t_*=\Theta(\Delta^{-1}).
    \end{aligned}
    \label{eq:appE-rpe-evolution-cost}
\end{equation}

\section{Proof of the main result and resource bounds}
\label{app:main-proof}

In this appendix, we state Theorem~\ref{thm:main-ground-energy}
formally and prove it by combining the success probability of gap
estimation, the conditional energy guarantee, and the resource bounds
established in the preceding appendices.
We use the known interval $I_0$ assumed in
Sec.~\ref{subsec:two-level-assumption}.

\begin{mainthmformal}[Parallel ground-state energy estimation, formal]
Under the assumptions in Sec.~\ref{subsec:two-level-assumption},
fix $\kappa_a>0$ and set $\varepsilon_a=\kappa_a/P$.
For any $\delta\in(0,1)$ and any positive integer $K$ such that
$P=2^{K-1}$ satisfies
\begin{equation}
    \begin{aligned}
        P\geq\max\Bigl\{
            &2,\,
            \frac{\kappa_a}{\gamma_f q_{\min}},\,
            \frac{4\pi C_\Delta\kappa_a}{\theta_{\rm p}\sqrt{q_{\min}}},\\
            &\frac{16\pi^2C_\Delta^2\kappa_a^2}{\theta_{\rm p}^2q_{\min}},\,
            \frac{2C_\Delta\kappa_a}{\theta_{\rm p}q_{\min}}
        \Bigr\},
    \end{aligned}
    \label{eq:main-P-threshold}
\end{equation}
the proposed procedure estimates $E_0$ with additive error
\begin{equation}
    |\widehat E_0-E_0|\leq\frac{C_E\Delta}{c_0P}
    \label{eq:main-formal-error}
\end{equation}
with probability at least $1-\delta$, and its total
Hamiltonian-evolution time and depth satisfy
Eq.~\eqref{eq:main-resource-bound} with maximum degree of
parallelization $P$.
\end{mainthmformal}

\begin{proof}[Proof of Theorem~\ref{thm:main-ground-energy}]
We choose the remaining parameters of the procedure as
\begin{equation}
    \delta_a=\delta_R=\frac{\delta}{2},
    \qquad \alpha=\frac{\pi}{4}.
    \label{eq:confidence-budget}
\end{equation}
The threshold in Eq.~\eqref{eq:main-P-threshold} collects the
conditions of Lemma~\ref{lem:pae-resources},
Eqs.~\eqref{eq:appD-P-threshold-bias}
and~\eqref{eq:appD-P-threshold-vis}, and
Appendix~\ref{app:attenuated-rpe}, so that the results of these
appendices apply.
Since $\theta_{\rm p}$, $\gamma_f$, and $C_\Delta$ in
Eqs.~\eqref{eq:gap-fixed-time} and~\eqref{eq:gap-fine-event-revised}
depend only on $R_\Delta$, this threshold depends only on $q_{\min}$,
$R_\Delta$, and $\kappa_a$.

We first combine the success probability of gap estimation with the
conditional energy guarantee.
By Corollary~\ref{cor:gap-additive}, the amplitude-success event
$\mathcal G_a$ in Eq.~\eqref{eq:amplitude-success-event} satisfies
$\Pr(\mathcal G_a^c)\leq\delta_a$.
For every gap estimate $\widehat\Delta$ obtained on $\mathcal G_a$,
Eq.~\eqref{eq:appE-conditional-energy-guarantee} bounds the
energy-estimation failure probability by $\delta_R$, with a
constant $C_E$ uniform over these gap estimates.
Averaging this conditional bound gives
\begin{equation}
    \begin{aligned}
        \Pr\!\left(
            |\widehat E_0-E_0|>\frac{C_E\Delta}{c_0P}
        \right)
        &\leq \Pr(\mathcal G_a^c)
            +\delta_R\Pr(\mathcal G_a)\\
        &\leq\delta_a+\delta_R=\delta.
    \end{aligned}
    \label{eq:main-energy-failure-bound}
\end{equation}
This proves Eq.~\eqref{eq:main-formal-error}, and hence
Eq.~\eqref{eq:main-additive-bound}, with probability at least
$1-\delta$.

We next combine the Hamiltonian-evolution resources of PAE and RPE.
Substituting $\varepsilon_a=\kappa_a/P$ and the choices in
Eq.~\eqref{eq:confidence-budget} into
Eqs.~\eqref{eq:appC-pae-evolution-resources}
and~\eqref{eq:appE-rpe-evolution-cost}, we obtain
\begin{equation}
    \begin{aligned}
        T_H
        &=T_H^{\rm PAE}+T_H^{\rm RPE}\\
        &=\mathcal O\!\left(
            \frac{P\log P}{\Delta}\log\frac{2}{\delta}
        \right),\\
        D_H
        &=\max\{D_H^{\rm PAE},D_H^{\rm RPE}\}\\
        &=\mathcal O\!\left(\frac{\log P}{\Delta}\right).
    \end{aligned}
    \label{eq:resource-sum}
\end{equation}
These bounds hold for every measurement outcome, since
Eq.~\eqref{eq:revival-calibration-time-ratio} bounds $t_*$
for every gap estimate.
The $r_a$ independent PAE runs in
Eq.~\eqref{eq:pae-confidence-repetitions} reuse the same registers,
so the maximum degree of parallelization remains $P$.
This proves Eq.~\eqref{eq:main-resource-bound}.
\end{proof}

\section{Robustness to residual spectral weight}
\label{app:residual-weight}

In this appendix, we establish upper bounds on the estimation error and the required resources of the proposed algorithm in the presence of residual components.
The proof proceeds in three steps.
First, in Sec.~\ref{subsec:residual-calibration}, we bound the gap-estimation error $|\widehat\Delta-\Delta|$ in the presence of the residual components.
Second, in Sec.~\ref{subsec:residual-readout}, at $t_*=2\pi/\widehat\Delta$ determined from the resulting estimate, we derive a lower bound on $|g(t_*)|^P$ and bound the deviation of the phase of $g(t_*)^P$ from $E_0Pt_*$.
Third, in Sec.~\ref{subsec:residual-main}, we use these bounds to evaluate the final energy-estimation error of RPE and combine the resources of the gap estimation and RPE to obtain the total resource bounds for the algorithm.

\subsection{Setting and proof overview}
\label{subsec:residual-setting}

We examine how a small total weight on additional eigenstates affects the accuracy and resource guarantees of the two-level protocol.
We consider an input state of the form
\begin{equation}
    \ket{\psi}
    =\alpha_0\ket{E_0}+\alpha_i\ket{E_i}
    +\sum_{\ell\notin\{0,i\}}\alpha_\ell\ket{E_\ell},
    \qquad
    c_\ell:=|\alpha_\ell|^2,
    \label{eq:residual-state}
\end{equation}
where $\sum_\ell c_\ell=1$, $E_0$ is the ground-state energy, and $\Delta:=E_i-E_0>0$ is the gap estimated by the protocol.
We define the residual weight as
\begin{equation}
    c_{\mathrm{res}}:=\sum_{\ell\notin\{0,i\}}c_\ell=1-c_0-c_i.
    \label{eq:residual-weight}
\end{equation}
The residual energies are arbitrary and unknown, subject only to $E_0$ being the ground-state energy; the bounds below hold uniformly over these energies.

We retain the prior information assumed in Sec.~\ref{subsec:two-level-assumption}: the known gap bounds $\Delta_{\min}\leq\Delta\leq\Delta_{\max}$ and a known interval $I_0$ containing $E_0$ with $|I_0|\leq\Delta/4$.
We further assume
\begin{equation}
    q:=c_0c_i\geq q_{\min}>0,
    \qquad
    Pc_{\mathrm{res}}\leq\eta,
    \label{eq:residual-assumptions}
\end{equation}
where $q_{\min}$ and $\eta\geq0$ are known constants.
Throughout the asymptotic analysis, we hold $q_{\min}$, $\eta$, and the prior gap-interval ratio $\Delta_{\max}/\Delta_{\min}$ fixed.

Under these assumptions, accounting for the reduction in $|g(t_*)|^P$ and the increase in $|E_{\rm eff}-E_0|$ in the presence of the residual components, we show that for any $\delta\in(0,1)$ and sufficiently large $P=2^{K-1}$ with a positive integer $K$, the resulting estimate satisfies
\[
    |\widehat E_0-E_0|
    =\mathcal O\left(\frac{(1+\eta)\Delta}{c_0P}\right)
\]
with probability at least $1-\delta$ (Theorem~\ref{thm:residual-main}), while the total Hamiltonian-evolution time and depth satisfy
\[
    T_H=\mathcal O\left(\frac{P\log P}{\Delta}\log\frac{2}{\delta}\right),
    \qquad
    D_H=\mathcal O\left(\frac{\log P}{\Delta}\right),
\]
as in Eq.~\eqref{eq:main-resource-bound}.

To quantify the effect of the additional eigenstates, we separate their contribution to the single-copy signal:
\begin{equation}
    \begin{aligned}
        g(t)&=g_2(t)+r(t),\\
        g_2(t)&:=e^{\mathrm{i}E_0t}
        \left(c_0+c_i e^{\mathrm{i}\Delta t}\right),\\
        r(t)&:=\sum_{\ell\notin\{0,i\}}
        c_\ell e^{\mathrm{i}E_\ell t},
        \qquad |r(t)|\leq c_{\mathrm{res}}.
    \end{aligned}
    \label{eq:residual-decomposition}
\end{equation}

The proof follows the two stages of the protocol.
First, we bound the perturbation of the survival probabilities and propagate it into the gap estimate using the stability analysis of Appendix~\ref{app:gap-estimation-success-event}.
Second, at $t_*=2\pi/\widehat\Delta$, we bound the energy bias and the visibility loss caused by both the gap-estimation error and the residual signal.
We then apply Lemmas~\ref{lem:rpe-additive}
and~\ref{lem:stable-phase-lift} in
Appendix~\ref{app:attenuated-rpe} to bound
$|\widehat E_0-E_0|$, and combine the PAE and RPE
resources.

\subsection{Effect on gap estimation}
\label{subsec:residual-calibration}

In this subsection, we bound the gap-estimation error $|\widehat\Delta-\Delta|$ in the presence of the residual components using Lemma~\ref{lem:gap-perturbation}.
The gap estimate $\widehat\Delta$ is computed from
$\widehat a_\tau$ and $\widehat a_{2\tau}$ based on the relation
in Eq.~\eqref{eq:gap-cosine-relation} satisfied by the two-level
expression
\begin{equation}
    a_s^{(2)}
    :=1-4q\sin^2\left(\frac{\Delta s}{2}\right).
    \label{eq:residual-reference}
\end{equation}
The superscript $(2)$ distinguishes this expression from the actual
survival probability $a_s=|g(s)|^2$, which includes the residual
components.
When the condition of Lemma~\ref{lem:gap-perturbation} is satisfied, its bound gives
\begin{equation}
    |\widehat\Delta-\Delta|
    \leq\frac{C_\Delta}{q\tau}
    \max_{s\in\{\tau,2\tau\}}|\widehat a_s-a_s^{(2)}|.
\end{equation}
In the presence of the residual components, $|\widehat a_s-a_s^{(2)}|$ on the right-hand side can be bounded by inserting the actual survival probability $a_s=|g(s)|^2$ estimated by PAE:
\begin{equation}
    |\widehat a_s-a_s^{(2)}|
    \leq|\widehat a_s-a_s|+|a_s-a_s^{(2)}|.
\end{equation}
It therefore suffices to bound the deviation $|a_s-a_s^{(2)}|$ ($s\in\{\tau,2\tau\}$) of the survival probability itself caused by the residual components, in addition to the PAE estimation error $|\widehat a_s-a_s|$.
Below, we first bound $|a_s-a_s^{(2)}|$ (Lemma~\ref{lem:residual-survival}) and then combine it with the PAE estimation error in the relation above to obtain an upper bound on $|\widehat\Delta-\Delta|$.

The following lemma bounds its deviation from the actual
survival probability $a_s=|g(s)|^2$.

\begin{lemma}[Survival probabilities under residual weight]
\label{lem:residual-survival}
For every $s\in\mathbb R$,
\begin{equation}
    0\leq a_s^{(2)}-a_s\leq4c_{\mathrm{res}}.
    \label{eq:residual-survival-bound}
\end{equation}
\end{lemma}

\begin{proof}
We use the signal decomposition in Eq.~\eqref{eq:residual-decomposition}.
Since $c_0+c_i=1-c_{\mathrm{res}}$, the two-level contribution satisfies
\begin{equation}
    \begin{aligned}
        |g_2(s)|^2
        &=(1-c_{\mathrm{res}})^2
          -4q\sin^2\left(\frac{\Delta s}{2}\right)\\
        &=a_s^{(2)}-2c_{\mathrm{res}}+c_{\mathrm{res}}^2,
    \end{aligned}
    \label{eq:residual-g2-modulus}
\end{equation}
and $|g_2(s)|\leq1-c_{\mathrm{res}}$.
Together with $|r(s)|\leq c_{\mathrm{res}}$, this gives
\begin{equation}
    \begin{aligned}
        a_s
        &\leq |g_2(s)|^2
          +2|g_2(s)|\,|r(s)|+|r(s)|^2\\
        &\leq |g_2(s)|^2+2c_{\mathrm{res}}(1-c_{\mathrm{res}})+c_{\mathrm{res}}^2\\
        &=a_s^{(2)}.
    \end{aligned}
\end{equation}
For the opposite bound, we obtain
\begin{equation}
    \begin{aligned}
        a_s
        &\geq |g_2(s)|^2-2|g_2(s)|\,|r(s)|\\
        &\geq |g_2(s)|^2-2c_{\mathrm{res}}(1-c_{\mathrm{res}})\\
        &=a_s^{(2)}-4c_{\mathrm{res}}+3c_{\mathrm{res}}^2\\
        &\geq a_s^{(2)}-4c_{\mathrm{res}}.
    \end{aligned}
\end{equation}
Combining the two inequalities proves the claim.
\end{proof}

We next combine this deterministic perturbation with the statistical error of PAE.
For a target additive error $\varepsilon_a>0$ and
a failure probability $\delta_a\in(0,1)$, let
$\widehat a_\tau$ and $\widehat a_{2\tau}$ be the PAE
estimates defined immediately before
Eq.~\eqref{eq:pae-confidence-repetitions}.
Define the success event
\begin{equation}
    \mathcal A_{\rm res}
    :=
    \left\{
        \max_{s\in\{\tau,2\tau\}}
        |\widehat a_s-a_s|\leq\varepsilon_a
    \right\}.
    \label{eq:residual-amplitude-event}
\end{equation}
Taking the median of $r_a$ independent PAE runs as in Appendix~\ref{app:gap-estimation-success-event}, with the allocation in Eq.~\eqref{eq:pae-confidence-repetitions}, gives $\Pr(\mathcal A_{\rm res})\geq1-\delta_a$.
On this event, Lemma~\ref{lem:residual-survival} implies
\begin{equation}
    \max_{s\in\{\tau,2\tau\}}
    |\widehat a_s-a_s^{(2)}|
    \leq\varepsilon_a+4c_{\mathrm{res}}.
    \label{eq:residual-fine-errors}
\end{equation}

To obtain an upper bound on $|\widehat\Delta-\Delta|$ on $\mathcal A_{\rm res}$, we substitute Eq.~\eqref{eq:residual-fine-errors} into Lemma~\ref{lem:gap-perturbation}.
Since $q\geq q_{\min}$, if
\begin{equation}
    \varepsilon_a+4c_{\mathrm{res}}\leq\gamma_f q_{\min},
    \label{eq:residual-calibration-condition}
\end{equation}
then Eq.~\eqref{eq:residual-fine-errors} ensures that the condition $\max_{s\in\{\tau,2\tau\}}|\widehat a_s-a_s^{(2)}|\leq\gamma_f q$ of Lemma~\ref{lem:gap-perturbation} holds on $\mathcal A_{\rm res}$, and Eq.~\eqref{eq:gap-local-bound-revised} gives
\begin{equation}
    |\widehat\Delta-\Delta|
    \leq
    \frac{C_\Delta(\varepsilon_a+4c_{\mathrm{res}})}{q\tau},
    \label{eq:residual-gap-additive}
\end{equation}
where $\gamma_f$ and $C_\Delta$ are the constants defined in Eq.~\eqref{eq:gap-fine-event-revised}.

To show that $|\widehat\Delta-\Delta|=\mathcal O((1+\eta)\Delta/(qP))$ under the assumption $Pc_{\mathrm{res}}\leq\eta$ in Eq.~\eqref{eq:residual-assumptions}, we set the PAE accuracy to $\varepsilon_a=\kappa_a/P$ with a constant $\kappa_a>0$, as in the two-level case.
With $\varepsilon_a=\kappa_a/P$ and $Pc_{\mathrm{res}}\leq\eta$, Eq.~\eqref{eq:residual-calibration-condition} holds whenever
\[
    P\geq
    \frac{\kappa_a+4\eta}{\gamma_f q_{\min}}.
\]
Using $\tau=\Theta(\Delta^{-1})$ and $\Pr(\mathcal A_{\rm res})\geq1-\delta_a$, Eq.~\eqref{eq:residual-gap-additive} then gives, with probability at least $1-\delta_a$,
\begin{equation}
    |\widehat\Delta-\Delta|
    \leq
    \frac{C_\Delta(\kappa_a+4\eta)}{qP\tau}
    =
    \mathcal O\left(\frac{(1+\eta)\Delta}{qP}\right).
    \label{eq:residual-gap-scaling}
\end{equation}

\subsection{Signal at the estimated decay-free time}
\label{subsec:residual-readout}

In this subsection, we bound $|g(t_*)|^P$ and $|E_{\rm eff}-E_0|$ when the circuit of Fig.~\ref{fig:circuit-ghz} is run at $t_*=2\pi/\widehat\Delta$, where $\widehat\Delta$ is the gap estimate obtained in the presence of the residual components.
We proceed in two steps.
First, we bound $|g(t_*)|^P$ and $|E_{\rm eff}-E_0|$ in terms of $\widehat\Delta-\Delta$ and $c_{\mathrm{res}}$.
Second, we check that the bound on $|\widehat\Delta-\Delta|$ in Eq.~\eqref{eq:residual-gap-scaling} satisfies the assumptions made in the first step, and substitute it into these bounds to obtain $|g(t_*)|^P\geq(1-2c_{\mathrm{res}})^P[1-\mathcal O(P^{-1})]$ and $|E_{\rm eff}-E_0|=\mathcal O((1+c_{\mathrm{res}}P)\Delta/(c_0P))$.
These are the bounds in Eq.~\eqref{eq:residual-decay-and-bias-main}, which Sec.~\ref{subsec:estimated-revival} uses to extend Theorem~\ref{thm:main-ground-energy} to input states with residual weight.

To bound $|g(t_*)|^P$ and $|E_{\rm eff}-E_0|$ in terms of $\widehat\Delta-\Delta$ and $c_{\mathrm{res}}$, we separate $g(t_*)$ into the contribution of the two levels and that of the residual components.
Let $x:=(\widehat\Delta-\Delta)t_*$.
Since $\Delta t_*=2\pi-x$, Eq.~\eqref{eq:residual-decomposition} gives
\begin{equation}
    g(t_*)
    =e^{\mathrm{i}E_0t_*}
    \left[z(x)+\widetilde r\right],
    \label{eq:residual-signal-at-tstar}
\end{equation}
where
\begin{equation}
    \begin{aligned}
        z(x)&:=c_0+c_i e^{-\mathrm{i}x},\\
        \widetilde r&:=e^{-\mathrm{i}E_0t_*}r(t_*),
        \qquad |\widetilde r|\leq c_{\mathrm{res}}.
    \end{aligned}
    \label{eq:residual-z-rtilde}
\end{equation}
Using Eq.~\eqref{eq:residual-signal-at-tstar}, we bound $|E_{\rm eff}-E_0|$ in terms of $|\widehat\Delta-\Delta|$ and $c_{\mathrm{res}}$ in the following lemma.

\begin{lemma}
\label{lem:residual-phase-bias}
Suppose $c_{\mathrm{res}}\leq1/16$ and $qx^2\leq1/4$.
Then $z(u)\neq0$ for $|u|\leq|x|$, so that the argument $\vartheta(u)$ of $z(u)$ can be chosen to be continuous on $|u|\leq|x|$ with $\vartheta(0)=0$.
Define
\begin{equation}
    \begin{aligned}
        \varrho
        &:=\operatorname{Arg}\left(
            1+\frac{\widetilde r}{z(x)}
        \right),\\
        E_{\rm eff}
        &:=E_0+\frac{\vartheta(x)+\varrho}{t_*},
    \end{aligned}
    \label{eq:residual-effective-energy}
\end{equation}
where $\operatorname{Arg}$ denotes the principal argument.
Then
\begin{equation}
    |E_{\rm eff}-E_0|
    \leq
    2c_i|\widehat\Delta-\Delta|
    +\frac{\pi c_{\mathrm{res}}}{\sqrt2\,t_*}.
    \label{eq:residual-energy-bias-leak}
\end{equation}
\end{lemma}

\begin{proof}
We bound $|\vartheta(x)|$ and $|\varrho|$ separately and add the two bounds.

To bound $|\vartheta(x)|$, we first bound $|z(u)|$ from below.
For $|u|\leq|x|$,
\begin{equation}
    \begin{aligned}
        |z(u)|^2
        &=(1-c_{\mathrm{res}})^2-4q\sin^2(u/2)\\
        &\geq(1-c_{\mathrm{res}})^2-qu^2\\
        &\geq(15/16)^2-1/4>1/2.
    \end{aligned}
\end{equation}
Since $z(0)=1-c_{\mathrm{res}}>0$, the continuous argument $\vartheta$ is well defined with $\vartheta(0)=0$.
Its derivative obeys
\[
    |\vartheta'(u)|
    =\left|\operatorname{Im}\frac{z'(u)}{z(u)}\right|
    \leq\frac{c_i}{|z(u)|}
    \leq\sqrt2\,c_i.
\]
Integrating from $0$ to $x$ gives $|\vartheta(x)|\leq2c_i|x|$.

We next bound $|\varrho|$.
The lower bound $|z(x)|^2>1/2$ gives
\[
    \left|\frac{\widetilde r}{z(x)}\right|
    \leq\sqrt2\,c_{\mathrm{res}}<1.
\]
Thus $1+\widetilde r/z(x)$ has positive real part, and the disk of radius $|\widetilde r/z(x)|$ centered at $1$ gives
\begin{equation}
    |\varrho|
    \leq
    \arcsin\left|\frac{\widetilde r}{z(x)}\right|
    \leq\frac{\pi c_{\mathrm{res}}}{\sqrt2},
    \label{eq:residual-varrho-bound}
\end{equation}
where we used $\arcsin y\leq\pi y/2$ for $0\leq y\leq1$.

Adding $|\vartheta(x)|\leq2c_i|x|$ and Eq.~\eqref{eq:residual-varrho-bound}, dividing by $t_*$, and using $|x|/t_*=|\widehat\Delta-\Delta|$ proves Eq.~\eqref{eq:residual-energy-bias-leak}.
\end{proof}

Using Eq.~\eqref{eq:residual-signal-at-tstar}, we bound $|g(t_*)|^P$ in terms of $x$ and $c_{\mathrm{res}}$ in the following lemma.

\begin{lemma}
\label{lem:residual-visibility}
Under the assumptions of Lemma~\ref{lem:residual-phase-bias},
\begin{equation}
    |g(t_*)|^2
    \geq(1-2c_{\mathrm{res}})^2-qx^2.
    \label{eq:residual-visibility-exact}
\end{equation}
If, in addition, $Pc_{\mathrm{res}}\leq\eta$ and $qPx^2\leq1/4$, then every RPE stage with $P_k\leq P$ satisfies
\begin{equation}
    V_k:=|g(t_*)|^{P_k}
    \geq V_{\min}:=e^{-4\eta-1/4}.
    \label{eq:residual-visibility-uniform}
\end{equation}
\end{lemma}

\begin{proof}
We first prove Eq.~\eqref{eq:residual-visibility-exact} and then raise it to the power $P_k/2$ to prove Eq.~\eqref{eq:residual-visibility-uniform}.

The proof of Lemma~\ref{lem:residual-phase-bias} gives $|z(x)|\geq1/\sqrt2>c_{\mathrm{res}}$, so Eq.~\eqref{eq:residual-signal-at-tstar} and the reverse triangle inequality yield $|g(t_*)|\geq|z(x)|-c_{\mathrm{res}}>0$.
Using $|z(x)|\leq1-c_{\mathrm{res}}$, we obtain
\begin{equation}
    \begin{aligned}
        |g(t_*)|^2
        &\geq |z(x)|^2-2c_{\mathrm{res}}|z(x)|+c_{\mathrm{res}}^2\\
        &\geq(1-c_{\mathrm{res}})^2-qx^2
            -2c_{\mathrm{res}}(1-c_{\mathrm{res}})+c_{\mathrm{res}}^2\\
        &=(1-2c_{\mathrm{res}})^2-qx^2.
    \end{aligned}
\end{equation}

To prove Eq.~\eqref{eq:residual-visibility-uniform}, put
\[
    y:=4c_{\mathrm{res}}(1-c_{\mathrm{res}})+qx^2.
\]
The stated assumptions imply $0\leq y\leq1/2$.
Applying $\log(1-y)\geq-2y$ gives
\begin{equation}
    \begin{aligned}
        \log V_k
        &\geq\frac{P_k}{2}\log(1-y)\\
        &\geq-P_k y\\
        &\geq-P_k(4c_{\mathrm{res}}+qx^2)\\
        &\geq-4\eta-1/4.
    \end{aligned}
\end{equation}
Exponentiation proves Eq.~\eqref{eq:residual-visibility-uniform}.
\end{proof}

We next check that the assumptions $c_{\mathrm{res}}\leq1/16$ and $qPx^2\leq1/4$ of Lemmas~\ref{lem:residual-phase-bias} and~\ref{lem:residual-visibility} hold on the event $\mathcal A_{\rm res}$ for sufficiently large $P$, so that both lemmas apply there.
The first assumption follows from $Pc_{\mathrm{res}}\leq\eta$ in Eq.~\eqref{eq:residual-assumptions} whenever $P\geq16\eta$.
For the second, Eq.~\eqref{eq:residual-gap-scaling}, which holds on $\mathcal A_{\rm res}$ for $P\geq(\kappa_a+4\eta)/(\gamma_fq_{\min})$, implies
\begin{equation}
    qPx^2
    \leq
    \frac{C_\Delta^2(\kappa_a+4\eta)^2}{qP}
    \left(\frac{t_*}{\tau}\right)^2.
    \label{eq:residual-calibrated-exponent}
\end{equation}
Using $t_*/\tau\leq2\pi/\theta_{\rm p}$ in Eq.~\eqref{eq:revival-calibration-time-ratio} and $q\geq q_{\min}$, we find $qPx^2\leq1/4$ whenever
\begin{equation}
    P\geq\frac{16\pi^2C_\Delta^2(\kappa_a+4\eta)^2}{\theta_{\rm p}^2q_{\min}}.
    \label{eq:residual-P-threshold}
\end{equation}
Therefore, Eqs.~\eqref{eq:residual-energy-bias-leak}, \eqref{eq:residual-visibility-exact}, and~\eqref{eq:residual-visibility-uniform} hold on $\mathcal A_{\rm res}$.

Since Lemmas~\ref{lem:residual-phase-bias} and~\ref{lem:residual-visibility} hold on $\mathcal A_{\rm res}$, we substitute the bound on $|\widehat\Delta-\Delta|$ into Eqs.~\eqref{eq:residual-energy-bias-leak} and~\eqref{eq:residual-visibility-exact} to obtain the final bounds on $|E_{\rm eff}-E_0|$ and $|g(t_*)|^P$.
Substituting Eq.~\eqref{eq:residual-gap-additive} into Eq.~\eqref{eq:residual-energy-bias-leak} gives
\begin{equation}
    \begin{aligned}
        |E_{\rm eff}-E_0|
        &\leq
        \frac{2C_\Delta(\varepsilon_a+4c_{\mathrm{res}})}{c_0\tau}
        +\frac{\pi c_{\mathrm{res}}}{\sqrt2\,t_*}\\
        &=\mathcal O\left(
            \frac{(1+c_{\mathrm{res}}P)\Delta}{c_0P}
        \right)\\
        &=\mathcal O\left(
            \frac{(1+\eta)\Delta}{c_0P}
        \right).
    \end{aligned}
    \label{eq:residual-calibrated-bias}
\end{equation}
Here we used $c_i/q=1/c_0$, $\varepsilon_a=\kappa_a/P$, and $\tau,t_*=\Theta(\Delta^{-1})$.

We also bound $|g(t_*)|^P$ by substituting Eq.~\eqref{eq:residual-calibrated-exponent} into Eq.~\eqref{eq:residual-visibility-exact}.
For $P\geq2$, Eq.~\eqref{eq:residual-visibility-exact} and Bernoulli's inequality give
\begin{equation}
    \begin{aligned}
        |g(t_*)|^P
        &\geq(1-2c_{\mathrm{res}})^P
        \left(
            1-\frac{qx^2}{(1-2c_{\mathrm{res}})^2}
        \right)^{P/2}\\
        &\geq(1-2c_{\mathrm{res}})^P
        \left(
            1-\frac{Pqx^2}{2(1-2c_{\mathrm{res}})^2}
        \right)\\
        &=(1-2c_{\mathrm{res}})^P
        \left[1-\mathcal O(P^{-1})\right],
    \end{aligned}
    \label{eq:residual-decay-factor}
\end{equation}
where the last line follows from Eq.~\eqref{eq:residual-calibrated-exponent}.

\subsection{Energy guarantee and resource bounds}
\label{subsec:residual-main}

In this subsection, we bound the error $|\widehat E_0-E_0|$ and the total Hamiltonian-evolution time $T_H$ and depth $D_H$ of the algorithm for the input state in Eq.~\eqref{eq:residual-state} in Theorem~\ref{thm:residual-main}.
Section~\ref{subsec:estimated-revival} uses this theorem to extend Theorem~\ref{thm:main-ground-energy} to input states with residual weight.

\begin{theorem}
\label{thm:residual-main}
Under the assumptions of Sec.~\ref{subsec:residual-setting}, fix $\kappa_a>0$ and let $K$ be a positive integer such that $P=2^{K-1}$ satisfies $P\geq P_{\rm th}$, where
\begin{equation}
    \begin{aligned}
        P_{\rm th}
        :=\max\Bigl\{
            &16\eta,\,
            \frac{\kappa_a+4\eta}{\gamma_fq_{\min}},\,
            \frac{2C_\Delta(\kappa_a+4\eta)}{\theta_{\rm p}q_{\min}},\\
            &\frac{16\pi^2C_\Delta^2(\kappa_a+4\eta)^2}{\theta_{\rm p}^2q_{\min}}
        \Bigr\}.
    \end{aligned}
    \label{eq:residual-P-th}
\end{equation}
For any $\delta\in(0,1)$, choose
\begin{equation}
    \varepsilon_a=\frac{\kappa_a}{P},
    \qquad
    \delta_a=\delta_R=\frac{\delta}{2}.
    \label{eq:residual-confidence-budget}
\end{equation}
Use the gap-estimation procedure of Sec.~\ref{subsec:residual-calibration} and the RPE estimator of Lemma~\ref{lem:rpe-additive} with
\[
    \alpha=\frac{\pi}{4},
    \qquad
    V_{\min}=e^{-4\eta-1/4}.
\]
Choose the measurement coefficients $A$ and $B$ at the lower bounds specified in Eq.~\eqref{eq:rpe-shot-allocation}, and convert the phase estimate to an energy estimate using Eq.~\eqref{eq:ground-energy-estimator}.
Then
\begin{equation}
    |\widehat E_0-E_0|
    \leq C\frac{(1+\eta)\Delta}{c_0P}
    \label{eq:residual-scaling}
\end{equation}
with probability at least $1-\delta$, where $C$ is a constant independent of $\eta$.
For fixed $\eta$, the total Hamiltonian-evolution time and depth satisfy
\begin{equation}
    \begin{aligned}
        T_H
        &=\mathcal O\left(
            \frac{P\log P}{\Delta}
            \log\frac{2}{\delta}
        \right),\\
        D_H
        &=\mathcal O\left(
            \frac{\log P}{\Delta}
        \right)
    \end{aligned}
    \label{eq:residual-resources}
\end{equation}
for every measurement outcome, with maximum degree of parallelization $P$.
\end{theorem}

\begin{proof}
The proof proceeds as follows.
First, using the known width $|I_0|$, we check that $t_*|I_0|\leq\pi$, which guarantees that no aliasing occurs.
Next, using this, we bound $|\widehat E_0-E_0|$ from above by $d_{\Torus}(\widehat\phi_*,\phi_*)$ and $|E_{\rm eff}-E_0|$, and bound these two quantities on $\mathcal A_{\rm res}$.
Then, we consider the failure probability of the estimate.
Finally, we bound $T_H$ and $D_H$.

We first check that $t_*|I_0|\leq\pi$.
On $\mathcal A_{\rm res}$, Eq.~\eqref{eq:residual-gap-scaling} and $\Delta\tau\geq\theta_{\rm p}$ give $|\widehat\Delta-\Delta|\leq\Delta/2$, and hence $\widehat\Delta\geq\Delta/2$, for $P\geq2C_\Delta(\kappa_a+4\eta)/(\theta_{\rm p}q_{\min})$.
Together with $|I_0|\leq\Delta/4$, this gives $t_*|I_0|=2\pi|I_0|/\widehat\Delta\leq\pi$.

We next bound $|\widehat E_0-E_0|$ from above by $d_{\Torus}(\widehat\phi_*,\phi_*)$ and $|E_{\rm eff}-E_0|$.
Since $E_0\in I_0$ and $t_*|I_0|\leq\pi$, Lemma~\ref{lem:stable-phase-lift} and the circular triangle inequality give
\begin{equation}
    |\widehat E_0-E_0|
    \leq\frac{2}{t_*}
    d_{\Torus}(\widehat\phi_*,t_*E_0)
    \leq\frac{2}{t_*}d_{\Torus}(\widehat\phi_*,\phi_*)
    +2|E_{\rm eff}-E_0|.
    \label{eq:residual-pointwise-bound}
\end{equation}

We then bound $d_{\Torus}(\widehat\phi_*,\phi_*)$ and $|E_{\rm eff}-E_0|$ on $\mathcal A_{\rm res}$.
Lemma~\ref{lem:residual-visibility} gives $|g(t_*)|^P\geq V_{\min}$, so Lemma~\ref{lem:rpe-additive} gives $d_{\Torus}(\widehat\phi_*,\phi_*)\leq\alpha/P$ with probability at least $1-\delta_R$ for every $\widehat\Delta$ obtained on $\mathcal A_{\rm res}$.
On this event, Lemma~\ref{lem:residual-phase-bias}, Eq.~\eqref{eq:residual-gap-additive}, and $c_i/q=1/c_0$ turn Eq.~\eqref{eq:residual-pointwise-bound} into
\begin{equation}
    |\widehat E_0-E_0|
    \leq\frac{2\alpha}{Pt_*}
    +\frac{4C_\Delta(\varepsilon_a+4c_{\mathrm{res}})}{c_0\tau}
    +\frac{\sqrt2\pi c_{\mathrm{res}}}{t_*}.
    \label{eq:residual-main-bound}
\end{equation}
Substituting $\varepsilon_a=\kappa_a/P$ and $c_{\mathrm{res}}\leq\eta/P$, and using $\tau,t_*=\Theta(\Delta^{-1})$ and $c_0\leq1$, gives Eq.~\eqref{eq:residual-scaling}.

We then consider the failure probability of the estimate.
Equation~\eqref{eq:residual-scaling} fails only if $\mathcal A_{\rm res}$ fails or the RPE estimate fails on $\mathcal A_{\rm res}$.
Since $\Pr(\mathcal A_{\rm res}^c)\leq\delta_a$, the failure probability is at most $\delta_a+\delta_R=\delta$.

Finally, we bound $T_H$ and $D_H$.
For the gap estimation, PAE estimates the actual survival probabilities $a_s=|g(s)|^2$, so Lemma~\ref{lem:pae-resources} applies unchanged.
Substituting $\varepsilon_a=\kappa_a/P$ and $\delta_a=\delta/2$ into Eq.~\eqref{eq:appC-pae-evolution-resources} gives
\begin{equation}
    \begin{aligned}
        T_H^{\rm PAE}
        &=\mathcal O\left(
            \frac{P\log P}{\Delta}
            \log\frac{2}{\delta}
        \right),\\
        D_H^{\rm PAE}
        &=\mathcal O\left(
            \frac{\log P}{\Delta}
        \right).
    \end{aligned}
\end{equation}
For RPE, the coefficients $A$ and $B$ chosen at the lower bounds in Eq.~\eqref{eq:rpe-shot-allocation} scale as $V_{\min}^{-2}=e^{8\eta+1/2}$, which is independent of $P$ for fixed $\eta$.
Since each measurement at stage $k$ uses $P_k$ parallel evolutions of duration $t_*$, Eq.~\eqref{eq:rpe-resource-sums} gives
\begin{equation}
    \begin{aligned}
        T_H^{\rm RPE}
        &=2t_*\sum_{k=1}^{K}P_k\nu_k
        =\mathcal O\left(
            \frac{V_{\min}^{-2}P}{\Delta}
            \log\frac{2}{\delta}
        \right),\\
        D_H^{\rm RPE}
        &=t_*=\Theta(\Delta^{-1}).
    \end{aligned}
\end{equation}
Adding the total evolution times and taking the maximum depth proves Eq.~\eqref{eq:residual-resources}.
These bounds hold for every measurement outcome because Eq.~\eqref{eq:revival-calibration-time-ratio} bounds $t_*$ for every outcome and the numbers $\nu_k$ are fixed in advance.
The median repetitions in Eq.~\eqref{eq:pae-confidence-repetitions} reuse the same registers, so the maximum degree of parallelization remains $P$.
\end{proof}

\end{document}